\ifdefined\pdfoutput\pdfoutput=1\fi
\documentclass[aps,pra,reprint,amsmath,amssymb,superscriptaddress,onecolumn,longbibliography, notitlepage,nofootinbib,floatfix]{revtex4-1}

\ifdefined\pdfminorversion
\fi
\usepackage{graphicx}
\usepackage{mathtools}
\usepackage{braket}
\usepackage{siunitx}
\usepackage{listings}

\usepackage{xparse}

\NewDocumentCommand{\codeword}{v}{%
\texttt{\textcolor{black}{#1}}%
}

\usepackage{xcolor}
\usepackage[resetlabels]{multibib}
\newcites{supp}{Supplementary References}
\usepackage[hidelinks]{hyperref}

\makeatletter
\let\NAT@bibsetnum\NATx@bibsetnum
\ifdefined\Gread@transgrouptrue
  \let\Gread@transgrouptrue\Gread@transgroupfalse
\fi
\makeatother

\newcommand{\hideMainContents}{%
  \let\savedContentsLine\contentsline
  \renewcommand{\contentsline}[4]{}%
}
\newcommand{\showSupplementaryContents}{%
  \let\contentsline\savedContentsLine
}

\begin{document}
\addtocontents{toc}{\protect\hideMainContents}

\title{Neural Single-Pixel Imaging Turning Motion into Information with Sub-Pixel Precision}
\author{Yunong~Sun}
\affiliation{Nhu Department of Electrical Engineering and Computer Science, University of California, Irvine, CA 92697, USA}
\author{Joonhyuk~Seo}
\affiliation{Nhu Department of Electrical Engineering and Computer Science, University of California, Irvine, CA 92697, USA}
\author{Fei~Xia}
\email{Corresponding author: fei.xia@uci.edu}
\affiliation{Nhu Department of Electrical Engineering and Computer Science, University of California, Irvine, CA 92697, USA}
\affiliation{Beckman Laser Institute, University of California, Irvine, CA 92697, USA}

\begin{abstract}
\vspace{0.1in}
\section*{Abstract}
Motion is ubiquitous in real-world imaging and poses a fundamental challenge for systems that acquire spatial information sequentially. Single-pixel imaging and sensing are particularly attractive in  spectral ranges, photon regimes, and system configurations where conventional cameras are inefficient or impractical, but their sequential spatial encoding makes them intrinsically sensitive to relative motion between the object and illumination patterns. Such motion corrupts the measurement process, causing motion blur, artifacts, and loss of fine spatial information. Here we introduce neural single-pixel imaging (NeuSPI), a physics-based neural representation framework that addresses this long-standing limitation by jointly recovering a continuous canonical object and its time-dependent motion directly from raw single-pixel measurements. NeuSPI couples neural representations of object and motion through a differentiable forward model, enabling self-supervised reconstruction without ground-truth images, paired training data, or external motion sensors. Beyond motion compensation, NeuSPI exploits motion-induced sampling diversity to recover spatial information beyond the native modulation resolution. Across computer vision and biomedical imaging demonstrations, NeuSPI stabilizes motion-corrupted reconstructions, recovers translational and rotational trajectories from one-dimensional detector signals, and resolves sub-pixel spatial features. These results establish motion as a source of recoverable spatiotemporal information, enabling robust, high-resolution computational imaging and sensing of dynamic objects. 
\end{abstract}

\maketitle

\section{Introduction}

Motion is ubiquitous in real-world imaging. Biological specimens move, handheld and mobile sensors drift, and dynamic objects continuously change during measurement. Modern imaging systems must therefore recover spatial information under conditions where the object and the measurement process evolve simultaneously. This challenge becomes particularly acute in sequential imaging and sensing, where spatial information is encoded over time rather than captured in a single exposure. Single-pixel imaging and sensing rely on this sequential encoding method, acquiring spatial information using structured illumination, spatial modulation, or scanning, while a non-spatially resolving detector (often named a bucket detector) records the optical response~\cite{chan2017fast}. This sequential detection principle spans a broad class of computational and biomedical imaging modalities, including computational single-pixel imaging and laser-scanning optical microscopy~\cite{faccio2020non,duarte2008single, shapiro2008computational, bromberg2009ghost, gibson2020single, sun2019single, edgar2019principles, tajahuerce2014image, penketh2022implicit, musarra2019non}. Owing to the high sensitivity, broad spectral compatibility, and compact form factor, single-pixel detectors are particularly well-suited for photon-limited imaging, non-visible spectral sensing, and optical configurations where conventional detector arrays such as cameras are impractical~\cite{zhao2024single}.

Most single-pixel based reconstruction methods assume that the object remains static during the measurement window, such that all measurements can be interpreted as projections of the same underlying object~\cite{duarte2008single,gibson2020single,edgar2019principles}. The sequential nature of single-pixel measurements, however, makes this assumption fundamentally vulnerable to motion. In practical dynamic environments, relative motion between the object and the modulation pattern changes the spatial encoding associated with each measurement, causing the recorded one-dimensional signal to mix spatial structure with temporal motion~\cite{jauregui2022tracking}. As a result, conventional reconstruction can suffer from motion blur, geometric distortion, loss of high-frequency information and, in severe cases, complete reconstruction failure~\cite{monin2021single, li2023single, guo2025fast, li2024tracking, liu2025comprehensive}. This limitation is particularly important for handheld single-pixel cameras, mobile computational sensors, \textit{in vivo}  and live-cell optical microscopy, and other imaging scenarios where mechanical drift, sample motion, or physiological motion are difficult to avoid.

Complementary algorithmic strategies can partially mitigate motion artifacts through sliding-window reconstruction~\cite{kilcullen2022compressed}, reduced measurement requirements via adaptive sampling~\cite{li2025real,song2026photon,soldevila2015high} and learned priors~\cite{higham2018deep,li2020compressive}, or explicit motion estimation and compensation~\cite{wei2025motion,metzler2020keyhole}.

\begin{figure}[htbp]
    \centering
    \includegraphics[width=0.85\linewidth]{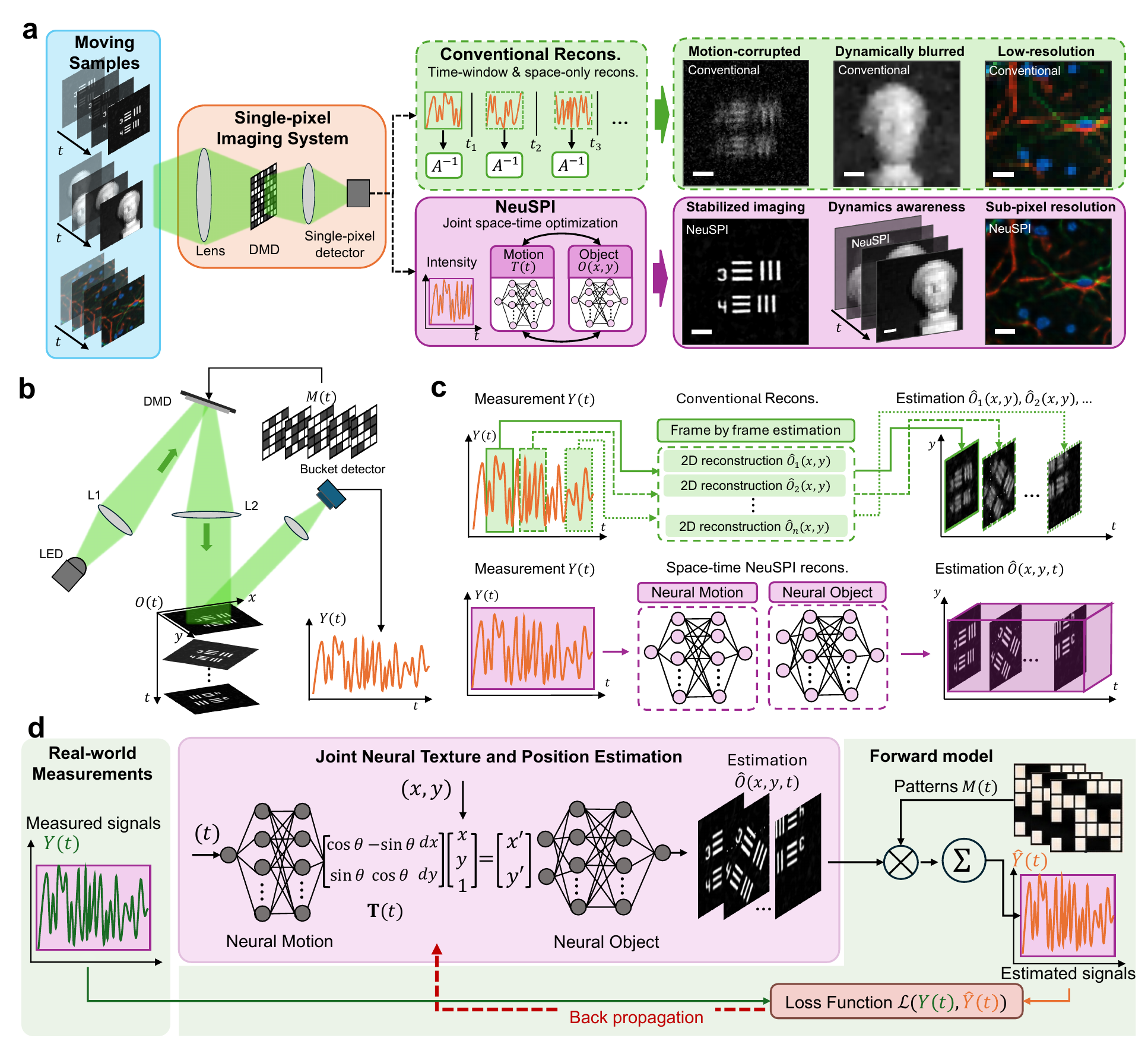}
    \caption{\textbf{Concept and framework of NeuSPI for dynamic single-pixel imaging.}
    \textbf{(a)} Overview of NeuSPI. Moving scenes are measured by a single-pixel imaging system using sequential spatial modulation. Conventional frame-by-frame reconstruction divides the measurements into short temporal windows, leading to motion corruption, dynamic blur, or reduced spatial resolution. NeuSPI instead jointly models object structure and motion over the full measurement sequence, enabling stabilized imaging, recovery of scene dynamics, and sub-pixel-resolved reconstruction.
    \textbf{(b)} Experimental setup and measurement formation for dynamic single-pixel imaging. A sequence of spatial modulation patterns $M(t)$ is projected onto a moving object $O(t)$, and the integrated optical response is recorded by a (single-pixel) bucket detector as a one-dimensional time-dependent signal $Y(t)$. Relative motion between the object and modulation patterns changes the spatial encoding of each measurement.
    \textbf{(c)} Conceptual comparison between conventional reconstruction and NeuSPI. Conventional dynamic single-pixel imaging typically partitions the measurement sequence into short temporal windows and reconstructs independent two-dimensional frames, which leads to a trade-off between motion blur and measurement insufficiency. NeuSPI instead uses the full time-resolved measurement sequence and jointly models the motion trajectory and the continuous object representation, yielding a space-time reconstruction $\hat{O}(x,y,t)$.
    \textbf{(d)} Self-supervised neural texture (object structure) and motion estimation in NeuSPI. A neural motion model predicts a time-dependent transformation $T(t)$, while a neural texture model represents the canonical object structure. The estimated dynamic object is passed through the physical single-pixel forward model with the modulation patterns $M(t)$ to synthesize estimated measurements $\hat{Y}(t)$. The discrepancy between measured and synthesized signals is back-propagated through the model, allowing NeuSPI to jointly recover the canonical object and its motion directly from raw measurements without ground-truth images or motion labels.}
    \label{fig:overview}
\end{figure}

Existing approaches to dynamic single-pixel imaging have primarily focused on suppressing or compensating for motion, often through modifications to the acquisition process. Hardware-based strategies, for example, increase the modulation speed to shorten the acquisition window~\cite{hahamovich2021single,kilcullen2022compressed,kanno2020high,veeraraghavan2010coded,tian2015computational} or design special patterns to simultaneously estimate object motion and perform imaging~\cite{guo2026motion,shao2026multichannel,phillips2017adaptive}, but this often imposes trade-offs among optical efficiency, field of view, pattern flexibility, signal-to-noise ratio, and system complexity. Complementary algorithmic strategies, including sliding-window reconstruction~\cite{kilcullen2022compressed}, low-sampling-ratio imaging~\cite{li2025real,song2026photon,soldevila2015high}, learned priors~\cite{higham2018deep,li2020compressive,liu2025comprehensive}, and motion-compensated reconstruction~\cite{wei2025motion,metzler2020keyhole,monin2021single}, can partially reduce motion artifacts by shortening the effective temporal window by reducing the number of measurements required for reconstruction, or explicitly estimating and correcting motion. These approaches nevertheless face an intrinsic trade-off: shorter acquisition windows reduce motion blur but provide fewer photons and fewer measurements, whereas longer windows improve conditioning and signal fidelity while accumulating greater motion-induced mismatch. Moreover, methods that depend on customized pattern sequences, auxiliary motion sensors, or restrictive motion models are difficult to generalize across the diverse modulation~\cite{higham2018deep, liu2025comprehensive, he2018ghost, peng2025large} and scanning schemes used in single-pixel imaging and laser-scanning optical microscopy.

These limitations motivate a different approach that addresses motion at the level of the measurement model itself. A more fundamental solution is to model the dynamic signal formation process directly. Instead of  first reconstructing a sequence of degraded frames and then applying post-processing, the latent object and its motion trajectory can be inferred from the raw time-resolved single-pixel measurements. Recent advances in neural spatiotemporal representations have shown that model-driven optimization with coordinate-based neural networks can provide a powerful framework for self-calibration and uncertainty-aware computational imaging~\cite{cao2024neural, feng2023neuws, jeong2021self, sun2026neotf, kang2024coordinate, sun2021deep, liu2022recovery}. Representative examples include neural space-time models for dynamic computational imaging~\cite{cao2024neural, wang2026video, kim2025space, gao2026model, yi2026high} and neural wavefront shaping~\cite{feng2023neuws,xie2024wavemo,sun2026neotf,kang2026adaptive, bertolotti2022imaging}, where the unknown object and latent physical variables are jointly optimized within a differentiable forward model. These approaches suggest that neural representations can serve not only as image priors~\cite{hui2024microdiffusion, shen2022nerp,zha2022naf}, but also as flexible parameterizations of hidden physical states~\cite{peng2021neural,yuce2022structured}.

Meanwhile, dynamic single-pixel imaging poses an even more compressed and ill-conditioned inverse problem than static single-pixel imaging, because the scalar bucket measurements encode both the object's structure and its time-varying motion~\cite{duarte2008single,monin2021single,li2023single,cao2024neural}. The measurement at each time point records only a single spatially integrated measurement with no direct spatial resolution, while the available information is often limited by sparse sampling, photon noise, and weak signal fluctuations~\cite{gibson2020single, lu2020comprehensive}. Under such limited measurements, directly introducing a generic motion field or unconstrained space-time neural representation provides insufficient physical constraint: making it difficult to disentangle motion-induced variations from the underlying spatial structure and leading to ambiguity in their joint estimation~\cite{metzler2020keyhole, levin2011understanding}. This ambiguity can destabilize optimization and makes reliable joint recovery of object structure and motion particularly challenging.

To address this ambiguity, here we introduce neural single-pixel imaging (NeuSPI) (Fig. \ref{fig:overview}), a physics-based neural representation framework for dynamic single-pixel imaging as the joint recovery of object structure and motion trajectory. NeuSPI represents the dynamic scene as a continuous canonical object together with a time-dependent neural trajectory describing its relative motion with respect to the imaging system, arising, for example, from sample motion, physiological motion, mechanical drift, or sensor motion~\cite{liu2025comprehensive}. The object and motion representations are coupled through a differentiable single-pixel forward model, enabling joint recovery directly from raw bucket measurements through self-supervised optimization.

In NeuSPI, each measurement is treated as a time-stamped physical observation of a continuous object under a specific pose. As illustrated in Fig.~\ref{fig:overview}(b), relative motion between the object and modulation pattern causes successive measurements to sample slightly different spatial positions, creating sub-pixel sampling diversity~\cite{cao2025sample,guo2026motion, litterio2025super}. Beyond recovering object structure and motion, NeuSPI can further exploit this additional sampling diversity to recover spatial features beyond the native modulation resolution, turning motion from a source of imaging artifacts into an additional source of useful spatial information.

We show that this single unified framework enables stabilized reconstruction under dynamic motion, trajectory estimation from one-dimensional single-pixel signals, and sub-pixel-resolved imaging through motion-induced sampling diversity (Fig.\ref{fig:overview}d). In simulations and experiments spanning computer vision and biomedical imaging, NeuSPI recovers resolution-enhanced images from motion-corrupted measurements, estimates translational and rotational trajectories, and resolves fine spatial structures beyond the nominal modulation grid. Together, these results establish a different paradigm for dynamic single-pixel imaging: motion is not merely a source of measurement corruption, but a recoverable physical variable that can provide additional information for imaging. By jointly modeling object structure, motion, and image formation, NeuSPI paves the way toward motion-aware, resolution-enhanced single-pixel imaging of dynamic scenes beyond the capabilities of conventional sequential acquisition and reconstruction (Fig. \ref{fig:overview}a, c)

\section{Results}
\subsection{NeuSPI stabilizes motion-corrupted single-pixel imaging}
\begin{figure}[htbp]
\centering
\includegraphics[width=0.9\linewidth]{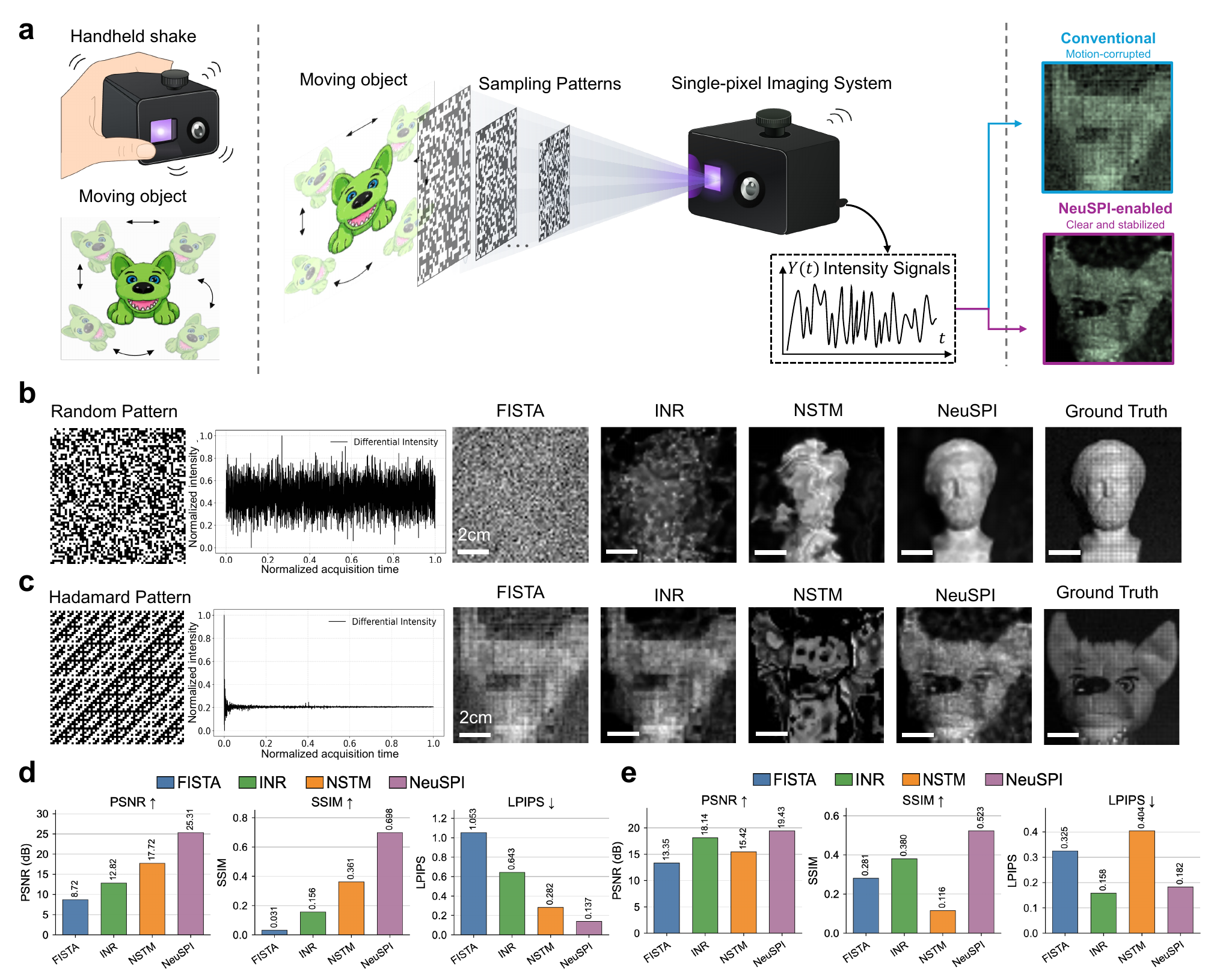}
\caption{\textbf{Stabilized single-pixel imaging under dynamics.}
\textbf{(a)} Conceptual illustration of motion-corrupted single-pixel imaging. Handheld shake and intrinsic object motion change the relative motion between the object and the projected modulation patterns during sequential acquisition. Conventional reconstruction treats the measurements as projections of a static object and therefore produces motion-corrupted images, whereas NeuSPI jointly estimates the canonical object and time-dependent motion to recover a stabilized reconstruction.
\textbf{(b)} Stabilized reconstruction under random binary modulation. The left panels show a representative random binary pattern and the corresponding measured differential intensity signal. Reconstructions are compared among FISTA, a static implicit neural representation (INR), a naive neural space-time model (NSTM), NeuSPI, and the ground truth.
\textbf{(c)} Stabilized reconstruction under Hadamard modulation. The left panels show a representative Hadamard pattern and the corresponding measured signal. NeuSPI maintains a more structurally faithful reconstruction under motion-corrupted Hadamard measurements compared with conventional and neural baselines.
\textbf{(d)} Quantitative comparison for random binary measurements using peak signal-to-noise ratio (PSNR), structural similarity index measure (SSIM), and learned perceptual image patch similarity (LPIPS).
\textbf{(e)} Quantitative comparison for Hadamard measurements using PSNR, SSIM, and LPIPS. Higher PSNR and SSIM indicate better image fidelity, whereas lower LPIPS indicates better perceptual similarity.}
\label{fig:stabilization}

\end{figure}

Motion is a common challenge in sequential imaging and can arise from sensor drift, physiological motion, or movement of the object itself. In single-pixel imaging, this motion disrupts the sequential spatial encoding and degrades conventional reconstruction quality (Fig.~\ref{fig:stabilization}a). 
As a first exploration, we examined whether NeuSPI can overcome this motion-induced degradation by jointly recovering object structure and motion directly from the raw measurements, without relying on external motion information.

To assess the practical impact of NeuSPI, we evaluated its stabilization capability under two of the most widely used modulation strategies: random binary patterns and Hadamard patterns. Random binary patterns provide incoherent measurements commonly used in compressive single-pixel imaging~\cite{duarte2008single, candes2006robust, donoho2006compressed}, whereas Hadamard patterns provide an orthogonal basis with high photon efficiency and are widely used in single-pixel imaging (SPI) and single-pixel-based laser scanning microscopy~\cite{zhang2017hadamard, lopez2022efficient, tobon2025hadamard} (see Supplementary Section~\hyperref[sec:secondorder]{S4A} for the corresponding sampling-matrix analysis of laser-scanning cases). To enable a more quantitative evaluation of motion effects, we digitally shifted the projected modulation patterns across the stationary object along predefined trajectories, which is equivalent to relative object motion during measurement. This provided known ground-truth motion for evaluation while keeping the trajectories hidden from all reconstruction methods. For each pattern type, we compared NeuSPI with three baselines: Fast Iterative Shrinkage-Thresholding Algorithm (FISTA)~\cite{beck2009fast}, a conventional optimization-based reconstruction method that remains widely used in computational imaging; a static implicit neural representation (INR)~\cite{sitzmann2020implicit}, which models only the spatial structure; and a naive neural space-time model (NSTM)~\cite{cao2024neural}, which models spatiotemporal variation with unconstrained motion field.

Under baseline reconstruction, the two modulation strategies responded differently to motion and produced distinct reconstruction artifacts (Fig.~\ref{fig:stabilization}b-d). For random binary modulation, each measurement mixes information from many spatial locations and spatial frequencies. As the object moves during acquisition, the same sequence of patterns interacts with different parts of the object, introducing temporal inconsistencies that violate the static-scene assumption used by conventional reconstruction methods. The distinct failure cases with baseline methods are illustrated in Fig.~\ref{fig:stabilization}b using a bust of Pythagoras as the test object. FISTA produced reconstructions dominated by noise and residual artifacts, because the motion-corrupted measurements no longer matched the static-object model assumed by the reconstruction. The static INR baseline improved spatial smoothness but remained heavily blurred and failed to recover clear object boundaries, while the NSTM baseline recovered a recognizable object but introduced substantial structural distortion by incorrectly explaining motion-induced temporal variations as changes in the reconstructed object itself. In contrast, NeuSPI recovered a stabilized image that closely preserved the overall shape, facial structure, and object boundaries observed in the ground truth, with substantially reduced motion artifacts and distortion.  

Hadamard modulation exhibited a different response to motion across the baseline reconstruction methods (see Fig.~\ref{fig:stabilization}c) as demonstrated using a three-dimensional sniffing-dog figurine from Thorlabs as the test object. In the ordered Hadamard acquisition used here, measurements progress from lower to higher sequency patterns, so the early measurements primarily encode coarse spatial structure. This gives Hadamard single-pixel imaging a degree of intrinsic robustness for recovering global appearance of the object when motion accumulated during the early acquisition period remains limited. However, as the acquisition proceeds to higher sequency patterns, motion-induced mismatch increasingly corrupts mid- and high-sequency information, leading to block-like artifacts, structured blur, and distorted fine details. NeuSPI substantially reduces these artifacts relative to FISTA, INR and NSTM by explicitly modeling the time-dependent rigid motion, indicating that the proposed motion-factorized representation can recover information that is otherwise lost or mis-registered during ordered Hadamard basis acquisition. We further analyzed the spatiotemporal sampling characteristics of the two modulation schemes. Random binary patterns provide broadband spatial-frequency constraints throughout the acquisition sequence, with measurement energy distributed more evenly over time. In contrast, sequency-ordered Hadamard patterns progressively encode spatial frequencies from low to high, resulting in measurement energy concentrated in the early acquisition stage for the tested scene (Supplementary Section~\hyperref[subsubsec:Pattern-based]{S4B.1} and Supplementary Fig.~\ref{fig:supp_pattern_sampling_cameraman}).

Our quantitative analysis further confirmed the stabilization performance (Fig.~\ref{fig:stabilization}d-e). Across both random binary and Hadamard measurements, NeuSPI achieved the highest PSNR and SSIM. For random binary measurements, NeuSPI reached 25.31 dB PSNR and 0.698 SSIM, with LPIPS reduced to 0.137, substantially outperforming the baselines. For Hadamard measurements, NeuSPI achieved 19.43 dB PSNR and 0.523 SSIM, while maintaining low perceptual error. Together, these results show that NeuSPI consistently improves reconstruction fidelity across different modulation strategies, with larger gains under random binary sampling where motion-induced measurement mismatch is more severe. We further characterized the operating range of NeuSPI through motion-frequency sweeps, showing how reconstruction performance varies across increasing trajectory complexity (Supplementary Section~\ref{sec:motion_ablation} and Supplementary Fig.~\ref{fig:supp_motion_frequency}).

\subsection{NeuSPI jointly recovers dynamic images and motion trajectories from single-pixel measurements}

\begin{figure}[htbp]
\centering
\includegraphics[width=0.85\linewidth]{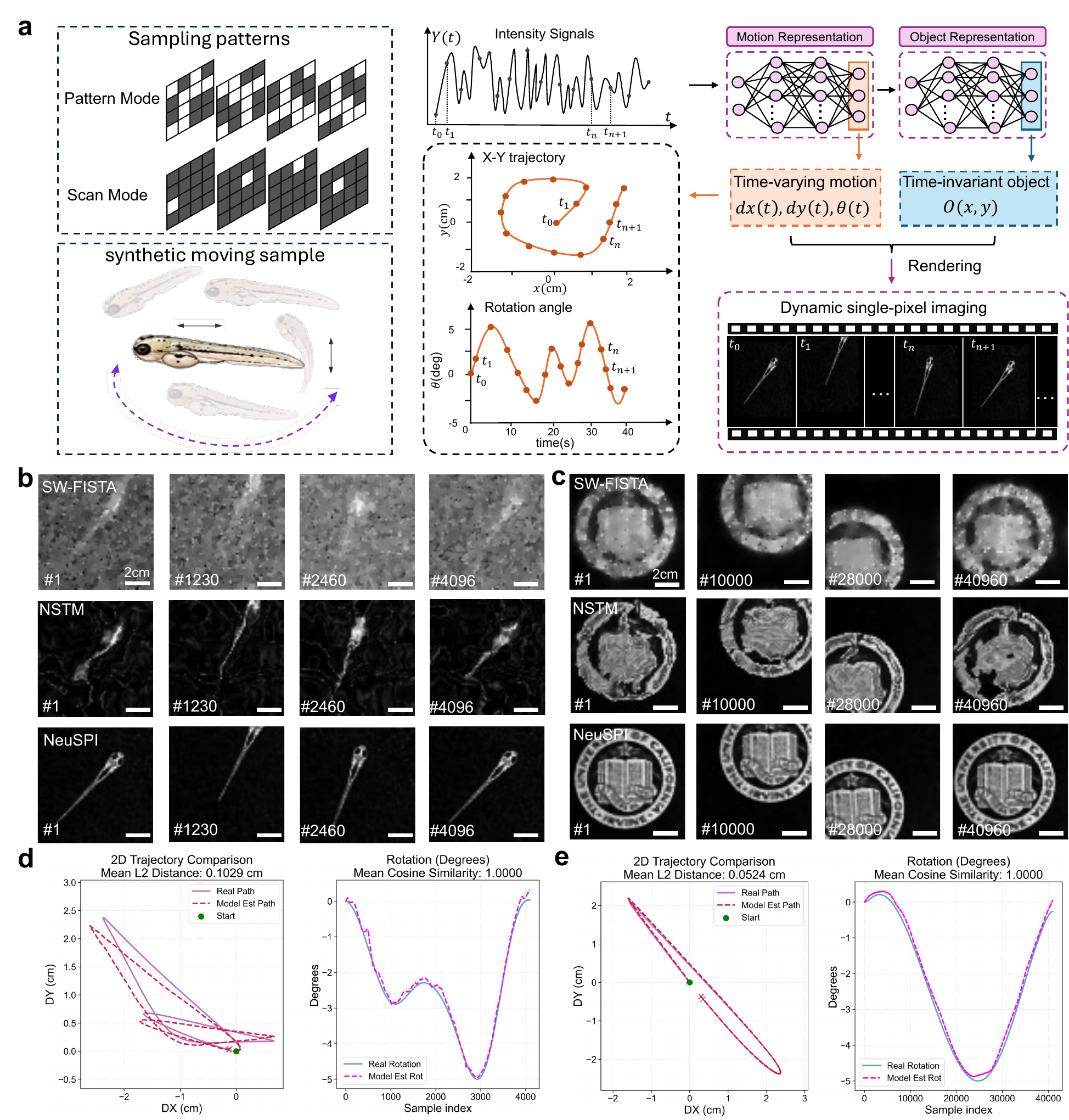}
\caption{\textbf{Dynamic imaging and global motion estimation from single-pixel measurements.}
\textbf{(a)} Schematic of dynamic single-pixel imaging and motion sensing. A fixed single-pixel imaging system measures a moving sample using either random pattern projection or random point scanning mode (see also Supplementary Section~\ref{sec:supp_sampling}). NeuSPI jointly estimates a time-invariant canonical object structure and a time-dependent motion trajectory from the measured bucket signal, enabling dynamic rendering and motion recovery.
\textbf{(b)} Dynamic reconstruction under random pattern projection. Sliding-window FISTA, NSTM, and NeuSPI are compared at representative measurement indices.
\textbf{(c)} Dynamic reconstruction under random point scanning mode. A higher sampling redundancy (1000\%) is used because each scan measurement provides a localized spatial constraint.
\textbf{(d)} Estimated translational trajectory and in-plane rotation corresponding to {(b)}. Translational accuracy is quantified by the mean L2 distance between estimated and ground-truth positions (0.1029 cm), corresponding to an approximately 2.7\% normalized position error relative to the trajectory span. Rotational accuracy is evaluated by cosine similarity. \textbf{(e)} Corresponding trajectory and rotation estimates for the random point scanning experiment in (c), with a mean L2 distance of 0.0524~cm, corresponding to an approximately 0.9\% normalized position error.}
 \vspace{-0.1in}
 \label{fig:motion_tracking}
\end{figure}

As motion can now be accounted for during reconstruction, a natural next question is whether it can also be recovered from the measurement itself. Unlike conventional tracking, where motion is inferred from spatially resolved image sequences or measured with auxiliary sensors, single-pixel acquisition provides only a one-dimensional sequence of spatially integrated measurements, in which object structure and motion are encoded together. Recovering both the dynamic object and its trajectory from this signal is therefore a highly underdetermined inverse problem, which we next address with NeuSPI.

To test this capability, we considered dynamic single-pixel measurements in which the optical system remained fixed while the sample underwent controlled global motion relative to the spatial modulation patterns (Fig.~\ref{fig:motion_tracking}a). We evaluated two representative acquisition modes: the first, random pattern projection, in which each measurement integrates information across a two-dimensional modulation pattern, and the second, random point scanning (see Supplementary Section~\hyperref[sec:secondorder]{S4A} for further analysis), in which each measurement probes only a localized spatial region. These two modes broadly represent common acquisition strategies in computational single-pixel imaging and laser-scanning optical microscopy, respectively. The two modes provide different measurement constraints. Because pattern projection multiplexes spatial information across the field of view whereas scanning provides only local measurements, the scan mode required greater sampling redundancy for stable joint reconstruction. We further analyze the spatial-temporal sampling properties and energy distribution of these sampling strategies and found that random point scanning provides more uniform spatiotemporal sampling (Supplementary Section~\hyperref[subsubsec:scanning-based]{S4B.2} and \hyperref[sec:supp_sampling_comparison]{S4C} and Supplementary Figs.~\ref{fig:supp_scan_sampling} and~\ref{fig:supp_pattern_sampling}).

In both acquisition modes,  NeuSPI uses the same measurement stream to recover the object’s spatial structure and its time-dependent motion. The motion representation estimates translational displacement and in-plane rotation over time, while the recovered canonical object representation can be transformed at arbitrary timestamps to reconstruct its dynamic evolution. Thus, the motion trajectory emerges directly from the single-pixel measurements as part of the reconstruction, without any external motion sensing.

Under random pattern projection, we evaluated NeuSPI using a synthetic moving zebrafish (Fig.~\ref{fig:motion_tracking}b). Sliding-window FISTA produced temporally localized reconstructions but suffered from low contrast, residual blur, and unstable fine structures because each window contained only a limited subset of measurements (Fig.~\ref{fig:motion_tracking}b). NSTM recovered stronger object-like contrast in some frames, but its unconstrained space-time representation allowed motion to be absorbed into non-physical appearance changes, leading to temporal inconsistency. In contrast, NeuSPI recovered a coherent zebrafish structure across the measurement sequence while preserving changes in position and orientation. The corresponding trajectory and rotation estimates agreed closely with the reference motion (Fig.~\ref{fig:motion_tracking}d), with a mean L2 distance of 0.1029 cm (approximately 2.7\% normalized position error), and the recovered in-plane rotation showed fidelity agreement with the reference trajectory (Fig.~\ref{fig:motion_tracking}d). These results demonstrate that NeuSPI can recover physically meaningful motion directly from the same single-pixel measurements used for dynamic image reconstruction.

We observed a similar strength of NeuSPI under random point scanning  using a translating and rotating UC Irvine logo (Fig.~\ref{fig:motion_tracking}c). Because each scan measurement probes only a localized region, 
this acquisition mode provides weaker information about the global object structure and is more sensitive to temporal misregistration than pattern projection. We therefore used greater sampling redundancy to provide broader spatial coverage and repeated constraints along the motion trajectory, conditions that should in principle facilitate reconstruction. Nevertheless, sliding-window FISTA and NSTM showed substantial structural degradation and temporal inconsistency, indicating that increased sampling alone cannot resolve the motion-induced mismatch. In contrast, NeuSPI preserved the logo geometry while recovering its translation and rotation over time. The estimated translational trajectory closely matched the reference motion, with a mean L2 distance of 0.0524 cm (approximately 0.9\% normalized position error), and the recovered in-plane rotation showed high-fidelity agreement with the reference trajectory (Fig.~\ref{fig:motion_tracking}e). These results demonstrate that NeuSPI can recover dynamic object structure and global motion across both spatially multiplexed pattern projection as well as localized random point scanning based acquisition.

This capability extends NeuSPI from motion correction to motion sensing without a dedicated motion sensor. By optimizing object structure and time-dependent motion jointly, NeuSPI turns motion into a measurable physical signal. 

\subsection{Sub-pixel motion enables resolution-enhanced single-pixel imaging}

\begin{figure}[htbp]
\centering
\includegraphics[width=0.9\linewidth]{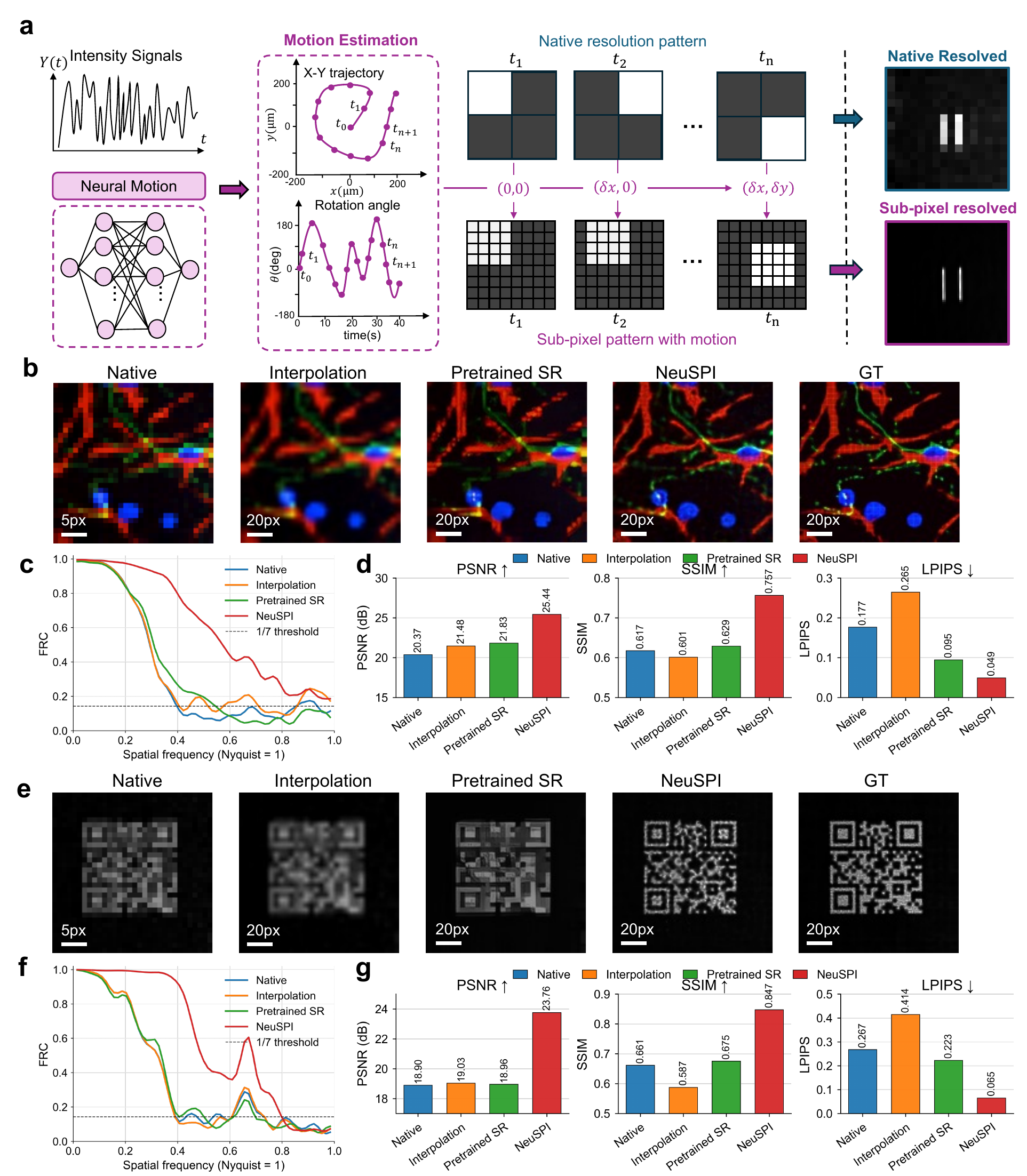}
\caption{\textbf{Motion-induced sub-pixel sampling enables sub-pixel-resolved single-pixel imaging.}
\textbf{(a)} Principle of motion-based sub-pixel resolution. The continuous motion trajectory estimated by the neural motion model maps native-resolution patterns to effective sub-pixel-shifted sampling patterns. Compared with reconstruction at the native pattern resolution, integrating these shifted measurements in a high-resolution coordinate representation enables sub-pixel-resolved reconstruction.
\textbf{(b)} Sub-pixel reconstruction of neuronal structures. Native denotes reconstruction of NeuSPI at the original pattern resolution. Interpolation denotes bilinear upsampling of the native reconstruction. Pretrained SR denotes image-domain super-resolution using an open-source pretrained model~\cite{yu2024scaling} applied after interpolation. NeuSPI denotes the proposed measurement-constrained reconstruction with fourfold finer sampling along each spatial dimension (16-fold more reconstructed spatial samples overall). GT, ground truth.
\textbf{(c)} Fourier ring correlation analysis for the neuronal-structure reconstruction in (b).
\textbf{(d)} Quantitative comparison for the neuronal-structure reconstruction using PSNR, SSIM, and LPIPS.
(e) Sub-pixel reconstruction of a QR-code object. NeuSPI recovers the high-contrast module structure more faithfully than interpolation and Pretrained SR, enabling recovery of the encoded information.
\textbf{(f)} Fourier ring correlation (FRC) analysis for the QR-code reconstruction in (e).
\textbf{(g)} Quantitative comparison for the QR-code reconstruction using PSNR, SSIM, and LPIPS. Higher PSNR and SSIM indicate better image fidelity, whereas lower LPIPS indicates better perceptual similarity.}
\label{fig:subpixel}
 \vspace{-0.3in}
\end{figure}

We finally explored whether NeuSPI could further exploit a rarely used source of information in dynamic single-pixel measurements: the sub-pixel spatial diversity created by relative motion. In conventional single-pixel imaging, the effective sampling resolution is largely determined by the resolution of the projected modulation patterns, since the measurements constrain object structure at the spatial scale defined by those patterns. Increasing the modulation resolution can provide access to finer detail, but typically reduces the optical signal per pattern and increases the measurement burden, creating a practical trade-off among spatial resolution, photon budget, and acquisition speed. Motion, however, introduces an additional source of spatial sampling diversity. Once the motion trajectory is recovered, it also reveals how the object was sampled throughout the acquisition. When the object shifts by a fraction of a modulation pixel, successive measurements probe slightly different spatial positions. We therefore explored whether NeuSPI could incorporate these recovered sub-pixel offsets into the forward model and use them to provide spatial constraints on a finer grid, enabling reconstruction beyond the native modulation resolution (Fig.~\ref{fig:subpixel}a). In this way, relative motion may serve as an effective finer-scanning mechanism that provides additional spatial information instead of simply degrading the reconstruction. Further analysis of motion-induced sampling diversity and sub-pixel distinguishability is provided in Supplementary Section~\ref{sec:supp_subpixel}.

To evaluate whether motion-induced sub-pixel offsets provide additional spatial constraints, we used random-binary modulation patterns at a relatively coarse native resolution and examined whether the recovered motion could support reconstruction on a finer spatial grid, corresponding to a higher effective sampling resolution. As a representative case, measurements were acquired with \(32\times32\)-pixel modulation patterns, which are commonly adopted in single-pixel imaging demonstrations to balance spatial sampling and acquisition burden and conventionally provide a reconstruction at the same native resolution. We then attempted to reconstruct the object at \(128\times128\) pixels, corresponding to fourfold finer sampling along each spatial dimension or a 16-fold increase in the total number of reconstructed spatial samples  (Fig.~\ref{fig:subpixel}a).  We compared NeuSPI with three references: reconstruction at the native \(32\times32\)-pixel resolution, bilinear interpolation of the native reconstruction to \(128\times128\) pixels, and a pretrained image super-resolution model~\cite{yu2024scaling} applied to the interpolated image, denoted as Pretrained SR (Fig.~\ref{fig:subpixel}b). This baseline represents image-domain restoration that uses learned natural-image priors but does not access the raw bucket measurements or the estimated sub-pixel trajectory. 

We evaluated the method first on color neuronal-structure image~\cite{universityoftokyo2018growing}. At the native resolution, the overall morphology remained visible, but many fine processes and boundaries were poorly resolved. Bilinear interpolation mainly enlarged and smoothed these structures (Fig.~\ref{fig:subpixel}b), while Pretrained SR produced a sharper image based on learned image priors. In contrast, NeuSPI recovered finer neuronal processes and clearer boundaries that more closely matched the ground truth. Furthermore, Fourier ring correlation showed reliable information extending to higher spatial frequencies (Fig.~\ref{fig:subpixel}c), supporting a gain in recoverable spatial detail rather than simple image sharpening. NeuSPI also achieved the best image fidelity, with a PSNR of \(25.44\) dB, SSIM of \(0.757\), and LPIPS of \(0.049\), compared with \(21.83\) dB, \(0.629\), and \(0.095\), respectively, for the strong image-domain baseline (Fig.~\ref{fig:subpixel}d).

To directly test whether the additional fine structure recovered by NeuSPI reflects genuine spatial information, we designed a QR-code experiment in which even small spatial errors in the module pattern can prevent successful decoding (Fig.~\ref{fig:subpixel}e). This provides a more direct functional validation than morphology or image-quality metrics alone. NeuSPI reconstructed the QR-code modules with sufficient fidelity to recover the embedded URL to our research lab homepage, whereas the native, interpolated, and Pretrained SR reconstructions could not be successfully decoded (Fig.~\ref{fig:subpixel}e). Although pretrained SR produced visually sharpened structures, these details were not physically constrained by the measurements~\cite{liang2021swinir,yu2024scaling}. Our quantitative analysis further confirmed this advantage, with NeuSPI achieving the highest PSNR (23.76 dB) and SSIM (0.847), the lowest LPIPS (0.065), and improved high-spatial-frequency recovery in FRC (Fig.~\ref{fig:subpixel}f,g). These results demonstrate that NeuSPI can recover genuine sub-pixel spatial information encoded in the measurements. Additional analysis of reconstruction-resolution scaling and its associated computational cost is provided in Supplementary Section~\hyperref[sec:supp_computational_cost]{S7C} and Supplementary Fig.~\ref{fig:sampling_res}.

\section{Discussion}
Motion is unavoidable in real-world imaging. Living samples move, physiological processes fluctuate, and imaging systems drift. Single-pixel imaging is increasingly used across similarly dynamic settings, including biomedical imaging, microscopy, mobile sensing, and non-visible spectral imaging. In these systems, motion is especially disruptive because spatial information is acquired sequentially and relative displacement changes the spatial encoding of the measurements themselves. Our results show that, with an appropriate physical model, motion can become part of the recoverable information in the measurement rather than only a source of degradation~\cite{jauregui2022tracking}. 

Building on this idea, NeuSPI jointly models object structure and time-dependent motion within a differentiable single-pixel forward model. The same framework supports three capabilities: stabilizing motion-corrupted reconstruction, recovering translational and rotational trajectories directly from one-dimensional bucket measurements, and exploiting sub-pixel motion to recover spatial detail beyond the native modulation resolution. Motion therefore shifts from a source of degradation, to a measurable physical quantity, and ultimately to an additional source of spatial information. The resolution-enhancement result highlights the broader value of this perspective. Increasing modulation resolution in single-pixel imaging usually increases measurement burden and reduces the optical signal available per pattern. NeuSPI instead uses sub-pixel motion already present during acquisition as an effective finer-scanning process. In the QR-code experiment, NeuSPI recovered the QR-code structure accurately enough to decode the embedded URL to our research lab homepage, while the native, interpolated, and pretrained super-resolution reconstructions could not. Together with FRC analysis and image-quality analysis, this supports that NeuSPI recovers genuine sub-pixel spatial information rather than visually plausible high-frequency features introduced by image priors.

Importantly, these capabilities do not depend on ground-truth dynamic images, paired training data, or externally measured motion trajectories. The measured bucket signal itself provides supervision through the physical model of single-pixel image formation. This self-supervised formulation makes NeuSPI suitable for settings where representative training data or external motion measurements are difficult to obtain, and may also allow existing time-resolved single-pixel datasets to be reanalyzed for information that was previously unused. These advantages also define the current boundaries of the framework. NeuSPI presently focuses on global in-plane translation and rotation. More complex dynamics, including non-rigid deformation, multiple moving objects, out-of-plane motion, and depth-dependent parallax, will require richer motion models. Performance also depends on motion diversity, photon budget, detector sensitivity, modulation speed, pattern design, measurement noise, and optimization accuracy. Future work can extend the motion representation, jointly optimize acquisition and reconstruction, and improve both hardware and computational efficiency.

Taken together, NeuSPI shows that motion changes not only the quality of a sequential measurement, but also the information it contains. By modeling that change directly, the same measurement stream can support stabilized imaging, motion sensing, and resolution enhancement. This opens a route toward computational imaging systems that use the interaction between hardware measurements and object dynamics to capture information that would otherwise remain inaccessible, with potential impact across biomedical imaging, mobile sensing, microscopy, and other dynamic sensing environments.

\section{Methods}

\subsection{NeuSPI forward model and self-supervised optimization}

NeuSPI models dynamic single-pixel imaging as a self-supervised inverse problem in which a time-invariant canonical object and a time-dependent motion trajectory are jointly estimated from the measured bucket signal. Let $M_k(\mathbf{x})$ denote the $k$-th modulation pattern, $y_k$ the corresponding single-pixel measurement, and $\mathbf{x}=(x,y)$ the spatial coordinate on the object plane. The dynamic single-pixel measurement is modeled as
\begin{equation}
y_k = \int_{\Omega} M_k(\mathbf{x}) O(\mathbf{x}, t_k)\, d\mathbf{x} + \eta_k ,
\label{eq:dynamic_spi}
\end{equation}
where $O(\mathbf{x},t_k)$ is the object intensity at the measurement time $t_k$, $\Omega$ is the field of view, and $\eta_k$ denotes measurement noise. Conventional single-pixel reconstruction assumes that $O(\mathbf{x},t_k)$ is static over the acquisition sequence. For differential measurements, $M_k$ denotes the effective mean-free modulation pattern obtained from the complementary pair. NeuSPI instead explicitly models the temporal variation as a motion transformation of a shared canonical object.

The dynamic object is represented as time-invariant spatial structures observed under a time-dependent in-plane motion:
\begin{equation}
\hat{O}(\mathbf{x},t)
=
B_{\theta_B}
\left(
T_{\theta_T}(t)
\begin{bmatrix}
x_i \\ y_i \\ 1
\end{bmatrix}
\right),
\label{eq:neuspi_representation}
\end{equation}
where $B_{\theta_B}$ is a coordinate-based neural representation of the canonical object and $T_{\theta_T}(t)$ is a neural motion model, which maps coordinates in the measurement frame to coordinates in the canonical object frame. In our implementation, the motion model predicts three parameters, horizontal displacement $d_x(t)$, vertical displacement $d_y(t)$, and in-plane rotation angle $\theta(t)$. These parameters form a $2\times3$ affine-form rigid transformation~\cite{jaderberg2015spatial}:
\begin{equation}
T_{\theta_T}(t)
=
\begin{bmatrix}
\cos\theta(t) & -\sin\theta(t) & d_x(t) \\
\sin\theta(t) & \cos\theta(t)  & d_y(t)
\end{bmatrix}.
\label{eq:motion_matrix}
\end{equation}
Spatial coordinates are normalized and centered before applying the transformation. This parameterization constrains the dynamic object to be explained by a shared structure and a physically meaningful global motion trajectory, rather than by arbitrary frame-to-frame deformation.

The predicted bucket measurement is obtained by inserting Eq.~\eqref{eq:neuspi_representation} into the single-pixel forward model and evaluating the spatial integral on the discrete reconstruction grid:
\begin{equation}
\hat{y}_k =
\sum_{\mathbf{x}_i \in \Omega}
M_k(\mathbf{x}_i)\,
B_{\theta_B}\!\left(
T_{\theta_T}(t_k)
\begin{bmatrix}
x_i \\ y_i \\ 1
\end{bmatrix}
\right) .
\label{eq:measurement_prediction}
\end{equation}
The object and motion networks are optimized directly from the raw one-dimensional measurements by minimizing the discrepancy between the measured and predicted bucket signals:
\begin{equation}
\theta_B^\ast,\theta_T^\ast
=
\arg\min_{\theta_B,\theta_T}
\left[
\sum_k \rho(\hat{y}_k-y_k)
+
\lambda_{\mathrm{TV}}R_{\mathrm{TV}}(B_{\theta_B})
\right].
\label{eq:self_supervised_loss}
\end{equation}
where $\rho(\cdot)$ is the data-fidelity loss and $\mathcal{R}_{\mathrm{TV}}$ is a spatial total-variation regularization term applied to the canonical object. In all experiments, $\rho(\cdot)$ was implemented as the mean-squared error after normalizing the measured and predicted bucket signals. Because the loss is defined only on the measured bucket signal, the optimization does not require ground-truth images, ground-truth motion trajectories, or paired training data.

After optimization, the stabilized image is obtained by querying the canonical object $B_{\theta_B^{*}}$ in the reference coordinate system. Dynamic frames are generated by rendering Eq.~\eqref{eq:neuspi_representation} at selected timestamps, and the motion trajectory is directly obtained from $d_x(t)$, $d_y(t)$, and $\theta(t)$. For sub-pixel-resolved reconstruction, the same estimated trajectory is used to map native-resolution patterns into effective sub-pixel-shifted sampling patterns, and the canonical object is reconstructed on a grid finer than the native modulation resolution.

\subsection{Hardware setup and data acquisition}

Experiments were performed using a custom-built active single-pixel imaging system based on structured illumination and bucket detection. A projector (DLPDLCR471TPEMV evaluation module, Texas Instruments) was used as both the illumination source and the spatial modulation device. The projector was operated in $1920\times1080$ projector mode and displayed user-defined binary patterns. In this proof-of-concept demonstration, the pattern projection rate was limited to 6 Hz by the refresh-rate and synchronization constraints of the projector-camera system. A single-pixel bucket-detection scheme was used to record the optical response from the object. The detector (Basler ac640-750um camera)  was equipped with an 8--50 mm varifocal lens (see details in Supplementary Section~\ref{sec:supp_setup}), and the intensity within a fixed region of interest was spatially integrated to produce one bucket measurement per modulation pattern. The exposure time was set to 50 ms per measurement to ensure sufficient signal-to-noise ratio. Only the integrated intensity was used for reconstruction; no spatially resolved detector information was retained. 

For two-dimensional pattern-projection experiments, complementary binary patterns were used to obtain differential single-pixel measurements~\cite{soldevila2016computational} (see Supplementary Section~\ref{sec:supp_acquisition} for details). For each pattern $M_k$, its complement $\bar{M}_k$ was projected sequentially, and the measurement was computed as $y_k=y_k^{+}-y_k^{-}$. For scan-mode experiments, each measurement corresponded to a localized illumination pattern and was acquired using a single exposure without complementary subtraction.

For the stabilization experiments, both random binary and Hadamard patterns were used. For each pattern family, we acquired a motion-free dataset and a motion-corrupted dataset. The motion-free dataset served as the reference for quantitative evaluation. Controlled motion-corrupted measurements were generated by applying a predefined in-plane trajectory to the projected pattern sequence before projection onto a static object. This procedure emulates relative motion between the object and the structured illumination system while providing a known motion trajectory for validation (see Supplementary Section~\ref{sec:dynamicscene}).

For dynamic imaging and motion-sensing experiments, the system was kept fixed while the object underwent prescribed global motion relative to the spatial encoding sequence. We evaluated both random pattern mode and random point scanning mode. Random pattern mode provides spatially multiplexed measurements across the field of view, whereas scan mode provides localized measurements and therefore requires higher sampling redundancy for stable joint estimation of spatial structure and motion.

For sub-pixel-resolved imaging, native $32\times32$-pixel patterns were used to acquire motion-corrupted single-pixel measurements. NeuSPI used the estimated continuous motion trajectory to form effective sub-pixel-shifted sampling patterns and reconstructed the object with $128\times128$ pixels, corresponding to a fourfold finer spatial sampling along each dimension. A motion-free static acquisition using native $128\times128$-pixel patterns was collected as the high-resolution reference for quantitative evaluation only.

\subsection{Implementation details}

\subsubsection{Training Setup and Parameters}

Both the canonical object representation and the motion trajectory were implemented as coordinate-based multilayer perceptrons with two hidden layers and 64 hidden units per layer. Sinusoidal positional encoding~\cite{mildenhall2021nerf, tancik2020fourier} was applied to the input coordinates before the neural decoders to improve the representation of high-frequency spatial structures and temporally varying motion. For an input coordinate $\mathbf{u}$, the positional encoding with $L$ frequency bands is defined as
\begin{equation}
\gamma_L(\mathbf{u}) =
\left[
\mathbf{u},
\sin(2^0\pi\mathbf{u}), \cos(2^0\pi\mathbf{u}),
\ldots,
\sin(2^{L-1}\pi\mathbf{u}), \cos(2^{L-1}\pi\mathbf{u})
\right].
\end{equation}
Unless otherwise specified, we used $L_B=4$ for the canonical object representation and $L_T=2$ for the motion representation. The larger bandwidth for the object network allows recovery of fine image structure, whereas the lower bandwidth for the motion network encourages smoother and more physically plausible trajectories. The effect of scene positional-encoding bandwidth is further evaluated in Supplementary Section~\hyperref[sec:supp_scene_pe]{S7A} and Supplementary Fig.~\ref{fig:scene_pe}.

We used a coarse-to-fine positional-encoding annealing strategy~\cite{lin2021barf}. to improve optimization stability. During early training, only low-frequency encoding components were active, allowing the model to first recover the coarse object structure and global motion trajectory. Higher-frequency components were gradually introduced and were fully enabled after 4000 iterations. This schedule reduces premature fitting to high-frequency artifacts and improves convergence in the joint estimation of structure and pose.

All NeuSPI reconstructions were optimized from scratch for each measurement sequence using the Adam optimizer. The learning rates for both the canonical object decoder and the motion decoder were set to $1\times10^{-4}$. Unless otherwise specified, each reconstruction was trained for 10,000 iterations using the full set of projected patterns. SIREN activations~\cite{sitzmann2020implicit} were used in the neural decoders to improve the representation of continuous spatial and temporal signals. The loss was computed between the measured bucket signal and the signal predicted by the differentiable single-pixel forward model. A spatial total-variation regularization term was applied to the canonical object representation with weight $\lambda_{\mathrm{TV}}=10^{-1}$.

\subsubsection{Temporal Interpolative Optimization}
\label{sec:tempinterp}
For reconstruction in the proposed INR-based SPI framework, the model is required to predict a sequence of images with dimensions $T \times H \times W$. In practical SPI systems, however, the temporal length $T$ can become large, leading to high computational complexity and often necessitating optimization using randomly sampled temporal chunks.

To address this issue more efficiently, we introduce a temporal interpolative optimization strategy. Instead of directly predicting measurements for every temporal index $t$, the predicted object intensities are approximated via linear interpolation over a fixed sparse temporal grid $S = \{S_1, S_2, \dots, S_N\}$, where $S_N = T$ and $N \ll T$:

\begin{equation}
\hat{O}(\mathbf{x}, t)
=
(1-\alpha)\hat{O}(\mathbf{x}, S_n)
+
\alpha \hat{O}(\mathbf{x}, S_{n+1}),
\quad S_n \le t \le S_{n+1},
\end{equation}

where

\begin{equation}
\alpha = \frac{t-S_n}{S_{n+1}-S_n}.
\end{equation}

The proposed formulation assumes that both pixel values and motion trajectories between neighboring anchor frames change linearly over time, enabling intermediate frame reconstruction via linear interpolation. This interpolation is used only as a computational approximation for forward-model evaluation and does not change the canonical-object/pose factorization of NeuSPI. Under this assumption, piecewise linear interpolation provides a computationally efficient approximation of intermediate observations. Although the approximation is not physically exact, it becomes increasingly accurate as the anchor interval decreases and empirically exhibits stable optimization behavior in SPI reconstruction tasks. Furthermore, we empirically observe that the temporal interpolative optimization for the reconstruction of SPI remains effective in practice despite the approximation error introduced by the interpolation scheme. The accuracy-speed trade-off of temporal interpolative optimization compared with random temporal batching is evaluated in Supplementary Section~\hyperref[sec:supp_temporal_optimization]{S7B} and Supplementary Fig.~\ref{fig:interp}.

Another important advantage of the proposed formulation is that both the temporal grid $S$ and the spatial grid remain fixed throughout optimization. As a result, each iteration repeatedly executes the same tensor shapes and computational graph structure. This characteristic aligns particularly well with CUDA graph replay and graph-level optimization techniques provided in PyTorch, enabling effective reduction of execution overhead such as CUDA kernel launch costs. In practice, this optimization can be readily enabled using the \texttt{reduce-overhead} mode in \texttt{torch.compile}.

\subsubsection{Algorithm benchmark details}

We compared NeuSPI with conventional and neural reconstruction baselines. For the conventional optimization baseline, we used FISTA with total-variation regularization~\cite{beck2009fast, chambolle2004algorithm, li2013efficient} to solve a static single-pixel inverse problem:
\begin{equation}
\hat{\mathbf{o}} =
\arg\min_{\mathbf{o}}
\frac{1}{2}\|A\mathbf{o}-\mathbf{y}\|_2^2
+ \lambda_{\mathrm{TV}} \mathrm{TV}(\mathbf{o}) .
\end{equation}
where $\mathbf{A}$ is the sensing matrix formed by the projected patterns, $\mathbf{y}$ is the measured bucket signal, and $\mathbf{o}$ is the reconstructed image vector. We used $\lambda_{\mathrm{TV}}=0.05$, 100 FISTA iterations, and 5 Chambolle iterations for each TV proximal step. The FISTA step size was determined from the Lipschitz constant of $\mathbf{A}^{\top}\mathbf{A}$, estimated by power iteration. No additional random subsampling of the available measurements was used in this baseline. For multi-channel data, each channel was reconstructed independently. The static INR baseline used a coordinate-based neural representation for a single time-invariant object and was optimized through the same single-pixel forward model. The NSTM baseline used a pixel-wise motion field and space-time neural representation $O_{\theta}(\mathbf{x},t)$ to directly model dynamic appearance. For fair comparison, INR, NSTM, and NeuSPI used the same network depth, hidden width, optimizer, learning rate, number of iterations, and positional-encoding annealing schedule unless otherwise specified. The key difference is that INR does not model time, NSTM models time without a rigid motion constraint, and NeuSPI factorizes the dynamic object into a time-invariant spatial structure and a time-dependent in-plane motion trajectory. Image fidelity was evaluated using PSNR, SSIM, and LPIPS, and effective resolution was assessed using Fourier ring correlation~\cite{wang2004image, zhang2018unreasonable, nieuwenhuizen2013measuring, koho2019fourier}.

For the sub-pixel-resolved imaging experiment, we compared NeuSPI with two image-domain upsampling baselines. The interpolation baseline was obtained by applying bilinear interpolation to the native-resolution reconstruction, increasing the image size from $32\times32$ to $128\times128$. The Pretrained SR baseline was generated by applying SUPIR~\cite{yu2024scaling} to the interpolated image. Unlike NeuSPI, both interpolation and Pretrained SR operate only on the already reconstructed image and do not use the raw single-pixel measurements, the projected patterns, or the estimated sub-pixel motion trajectory. These baselines therefore evaluate whether the recovered high-frequency structures arise from measurement-constrained sub-pixel sampling or from image-domain post-processing alone.

\section*{Author Contributions}
Y.S. conceived the initial idea and further developed it with F.X. Y.S. built the experimental setup, established the imaging pipeline, and developed the reconstruction algorithms. J.S. provided mathematical foundation and performed extensive data analysis and ablation studies. Y.S., J.S., and F.X. wrote the manuscript. F.X. supervised the project.

\section*{Acknowledgments}
Y.S. acknowledges support from the Samueli PhD Student Fellowship. F.X. acknowledges partial support from startup funds from UC Irvine, the Samueli Foundation UCI–UCLA Collaboration Fund, an NVIDIA Academic Research Grant, the University of California Early Career Research Excellence Award, and NIH UG3 grant (number: 1UG3DA065120-01).

\section*{Data and code availability}
All data needed to evaluate the conclusions in the paper are present in the paper and/or the Supplementary Materials. Reconstruction codes including partial data for demo in each task are available \href{https://github.com/Xia-Research-Lab/NeuSPI}{https://github.com/Xia-Research-Lab/NeuSPI}.

\clearpage

\renewcommand{\bibsection}{}
\section*{References}
\bibliographystyle{npjqi}
\bibliography{references}

\begin{thebibliography}{10}
\expandafter\ifx\csname url\endcsname\relax
  \def\url#1{\texttt{#1}}\fi
\expandafter\ifx\csname urlprefix\endcsname\relax\def\urlprefix{URL }\fi
\providecommand{\bibinfo}[2]{#2}
\providecommand{\eprint}[2][]{\url{#2}}

\bibitem{chan2017fast}
\bibinfo{author}{Chan,~S.}~et~al.
\newblock \bibinfo{title}{Fast tracking of hidden objects with single-pixel
  detectors}.
\newblock \emph{\bibinfo{journal}{Electronics Letters}}
  \textbf{\bibinfo{volume}{53}}, \bibinfo{pages}{1005--1008}
  (\bibinfo{year}{2017}).

\bibitem{faccio2020non}
\bibinfo{author}{Faccio,~D.},~\bibinfo{author}{Velten,~A.} \&
  \bibinfo{author}{Wetzstein,~G.}
\newblock \bibinfo{title}{Non-line-of-sight imaging}.
\newblock \emph{\bibinfo{journal}{Nature Reviews Physics}}
  \textbf{\bibinfo{volume}{2}}, \bibinfo{pages}{318--327}
  (\bibinfo{year}{2020}).

\bibitem{duarte2008single}
\bibinfo{author}{Duarte,~M.~F.}~et~al.
\newblock \bibinfo{title}{Single-pixel imaging via compressive sampling}.
\newblock \emph{\bibinfo{journal}{IEEE signal processing magazine}}
  \textbf{\bibinfo{volume}{25}}, \bibinfo{pages}{83--91}
  (\bibinfo{year}{2008}).

\bibitem{shapiro2008computational}
\bibinfo{author}{Shapiro,~J.~H.}
\newblock \bibinfo{title}{Computational ghost imaging}.
\newblock \emph{\bibinfo{journal}{Physical Review A—Atomic, Molecular, and
  Optical Physics}} \textbf{\bibinfo{volume}{78}}, \bibinfo{pages}{061802}
  (\bibinfo{year}{2008}).

\bibitem{bromberg2009ghost}
\bibinfo{author}{Bromberg,~Y.},~\bibinfo{author}{Katz,~O.} \&
  \bibinfo{author}{Silberberg,~Y.}
\newblock \bibinfo{title}{Ghost imaging with a single detector}.
\newblock \emph{\bibinfo{journal}{Physical Review A—Atomic, Molecular, and
  Optical Physics}} \textbf{\bibinfo{volume}{79}}, \bibinfo{pages}{053840}
  (\bibinfo{year}{2009}).

\bibitem{gibson2020single}
\bibinfo{author}{Gibson,~G.~M.},~\bibinfo{author}{Johnson,~S.~D.} \&
  \bibinfo{author}{Padgett,~M.~J.}
\newblock \bibinfo{title}{Single-pixel imaging 12 years on: a review}.
\newblock \emph{\bibinfo{journal}{Optics express}}
  \textbf{\bibinfo{volume}{28}}, \bibinfo{pages}{28190--28208}
  (\bibinfo{year}{2020}).

\bibitem{sun2019single}
\bibinfo{author}{Sun,~M.-J.} \& \bibinfo{author}{Zhang,~J.-M.}
\newblock \bibinfo{title}{Single-pixel imaging and its application in
  three-dimensional reconstruction: a brief review}.
\newblock \emph{\bibinfo{journal}{Sensors}} \textbf{\bibinfo{volume}{19}},
  \bibinfo{pages}{732} (\bibinfo{year}{2019}).

\bibitem{edgar2019principles}
\bibinfo{author}{Edgar,~M.~P.},~\bibinfo{author}{Gibson,~G.~M.} \&
  \bibinfo{author}{Padgett,~M.~J.}
\newblock \bibinfo{title}{Principles and prospects for single-pixel imaging}.
\newblock \emph{\bibinfo{journal}{Nature photonics}}
  \textbf{\bibinfo{volume}{13}}, \bibinfo{pages}{13--20}
  (\bibinfo{year}{2019}).

\bibitem{tajahuerce2014image}
\bibinfo{author}{Tajahuerce,~E.}~et~al.
\newblock \bibinfo{title}{Image transmission through dynamic scattering media
  by single-pixel photodetection}.
\newblock \emph{\bibinfo{journal}{Optics Express}}
  \textbf{\bibinfo{volume}{22}}, \bibinfo{pages}{16945--16955}
  (\bibinfo{year}{2014}).

\bibitem{penketh2022implicit}
\bibinfo{author}{Penketh,~H.},~\bibinfo{author}{Barnes,~W.~L.} \&
  \bibinfo{author}{Bertolotti,~J.}
\newblock \bibinfo{title}{Implicit image processing with ghost imaging}.
\newblock \emph{\bibinfo{journal}{Optics Express}}
  \textbf{\bibinfo{volume}{30}}, \bibinfo{pages}{7035--7043}
  (\bibinfo{year}{2022}).

\bibitem{musarra2019non}
\bibinfo{author}{Musarra,~G.}~et~al.
\newblock \bibinfo{title}{Non-line-of-sight three-dimensional imaging with a
  single-pixel camera}.
\newblock \emph{\bibinfo{journal}{Physical Review Applied}}
  \textbf{\bibinfo{volume}{12}}, \bibinfo{pages}{011002}
  (\bibinfo{year}{2019}).

\bibitem{zhao2024single}
\bibinfo{author}{Zhao,~S.}~et~al.
\newblock \bibinfo{title}{Single-pixel transmission matrix recovery via
  two-photon fluorescence}.
\newblock \emph{\bibinfo{journal}{Science Advances}}
  \textbf{\bibinfo{volume}{10}}, \bibinfo{pages}{eadi3442}
  (\bibinfo{year}{2024}).

\bibitem{jauregui2022tracking}
\bibinfo{author}{Jauregui-S{\'a}nchez,~Y.},~\bibinfo{author}{Penketh,~H.} \&
  \bibinfo{author}{Bertolotti,~J.}
\newblock \bibinfo{title}{Tracking moving objects through scattering media via
  speckle correlations}.
\newblock \emph{\bibinfo{journal}{nature communications}}
  \textbf{\bibinfo{volume}{13}}, \bibinfo{pages}{5779} (\bibinfo{year}{2022}).

\bibitem{monin2021single}
\bibinfo{author}{Monin,~S.},~\bibinfo{author}{Hahamovich,~E.} \&
  \bibinfo{author}{Rosenthal,~A.}
\newblock \bibinfo{title}{Single-pixel imaging of dynamic objects using
  multi-frame motion estimation}.
\newblock \emph{\bibinfo{journal}{Scientific Reports}}
  \textbf{\bibinfo{volume}{11}}, \bibinfo{pages}{7712} (\bibinfo{year}{2021}).

\bibitem{li2023single}
\bibinfo{author}{Li,~S.},~\bibinfo{author}{Cai,~Y.},~\bibinfo{author}{Wang,~Y.},~\bibinfo{author}{Yao,~X.-r.}
  \& \bibinfo{author}{Zhao,~Q.}
\newblock \bibinfo{title}{Single-pixel imaging of a translational object}.
\newblock \emph{\bibinfo{journal}{Optics Express}}
  \textbf{\bibinfo{volume}{31}}, \bibinfo{pages}{5547--5560}
  (\bibinfo{year}{2023}).

\bibitem{guo2025fast}
\bibinfo{author}{Guo,~Z.}~et~al.
\newblock \bibinfo{title}{Fast localization and single-pixel imaging of the
  moving object using time-division multiplexing}.
\newblock \emph{\bibinfo{journal}{Optics Communications}}
  \textbf{\bibinfo{volume}{583}}, \bibinfo{pages}{131771}
  (\bibinfo{year}{2025}).

\bibitem{li2024tracking}
\bibinfo{author}{Li,~S.},~\bibinfo{author}{Yao,~X.-R.},~\bibinfo{author}{Zhang,~W.},~\bibinfo{author}{Wang,~Y.}
  \& \bibinfo{author}{Zhao,~Q.}
\newblock \bibinfo{title}{Tracking and fast imaging of a moving object via
  fourier modulation}.
\newblock \emph{\bibinfo{journal}{Physical Review Applied}}
  \textbf{\bibinfo{volume}{22}}, \bibinfo{pages}{044007}
  (\bibinfo{year}{2024}).

\bibitem{liu2025comprehensive}
\bibinfo{author}{Liu,~Z.}~et~al.
\newblock \bibinfo{title}{Comprehensive compensation of real-world degradations
  for robust single-pixel imaging}.
\newblock \emph{\bibinfo{journal}{Light: Science \& Applications}}
  \textbf{\bibinfo{volume}{14}}, \bibinfo{pages}{365} (\bibinfo{year}{2025}).

\bibitem{kilcullen2022compressed}
\bibinfo{author}{Kilcullen,~P.},~\bibinfo{author}{Ozaki,~T.} \&
  \bibinfo{author}{Liang,~J.}
\newblock \bibinfo{title}{Compressed ultrahigh-speed single-pixel imaging by
  swept aggregate patterns}.
\newblock \emph{\bibinfo{journal}{Nature Communications}}
  \textbf{\bibinfo{volume}{13}}, \bibinfo{pages}{7879} (\bibinfo{year}{2022}).

\bibitem{li2025real}
\bibinfo{author}{Li,~T.}~et~al.
\newblock \bibinfo{title}{Real-time single-pixel imaging of moving objects
  using foveated modulation patterns}.
\newblock \emph{\bibinfo{journal}{Optics Express}}
  \textbf{\bibinfo{volume}{33}}, \bibinfo{pages}{32838--32849}
  (\bibinfo{year}{2025}).

\bibitem{song2026photon}
\bibinfo{author}{Song,~K.}~et~al.
\newblock \bibinfo{title}{Photon-level single-pixel imaging for full-field
  sensing and dynamic region of interest adaptive capture}.
\newblock \emph{\bibinfo{journal}{Laser \& Photonics Reviews}}
  \bibinfo{pages}{e02483} (\bibinfo{year}{2026}).

\bibitem{soldevila2015high}
\bibinfo{author}{Soldevila,~F.},~\bibinfo{author}{Salvador-Balaguer,~E.},~\bibinfo{author}{Clemente,~P.},~\bibinfo{author}{Tajahuerce,~E.}
  \& \bibinfo{author}{Lancis,~J.}
\newblock \bibinfo{title}{High-resolution adaptive imaging with a single
  photodiode}.
\newblock \emph{\bibinfo{journal}{Scientific reports}}
  \textbf{\bibinfo{volume}{5}}, \bibinfo{pages}{14300} (\bibinfo{year}{2015}).

\bibitem{higham2018deep}
\bibinfo{author}{Higham,~C.~F.},~\bibinfo{author}{Murray-Smith,~R.},~\bibinfo{author}{Padgett,~M.~J.}
  \& \bibinfo{author}{Edgar,~M.~P.}
\newblock \bibinfo{title}{Deep learning for real-time single-pixel video}.
\newblock \emph{\bibinfo{journal}{Scientific reports}}
  \textbf{\bibinfo{volume}{8}}, \bibinfo{pages}{2369} (\bibinfo{year}{2018}).

\bibitem{li2020compressive}
\bibinfo{author}{Li,~F.},~\bibinfo{author}{Zhao,~M.},~\bibinfo{author}{Tian,~Z.},~\bibinfo{author}{Willomitzer,~F.}
  \& \bibinfo{author}{Cossairt,~O.}
\newblock \bibinfo{title}{Compressive ghost imaging through scattering media
  with deep learning}.
\newblock \emph{\bibinfo{journal}{Optics Express}}
  \textbf{\bibinfo{volume}{28}}, \bibinfo{pages}{17395--17408}
  (\bibinfo{year}{2020}).

\bibitem{wei2025motion}
\bibinfo{author}{Wei,~Y.-X.}~et~al.
\newblock \bibinfo{title}{Motion compensation for dynamic single-pixel imaging
  via optical flow in sliding windows}.
\newblock \emph{\bibinfo{journal}{Optics Express}}
  \textbf{\bibinfo{volume}{33}}, \bibinfo{pages}{39679--39702}
  (\bibinfo{year}{2025}).

\bibitem{metzler2020keyhole}
\bibinfo{author}{Metzler,~C.~A.},~\bibinfo{author}{Lindell,~D.~B.} \&
  \bibinfo{author}{Wetzstein,~G.}
\newblock \bibinfo{title}{Keyhole imaging: non-line-of-sight imaging and
  tracking of moving objects along a single optical path}.
\newblock \emph{\bibinfo{journal}{IEEE Transactions on Computational Imaging}}
  \textbf{\bibinfo{volume}{7}}, \bibinfo{pages}{1--12} (\bibinfo{year}{2020}).

\bibitem{hahamovich2021single}
\bibinfo{author}{Hahamovich,~E.},~\bibinfo{author}{Monin,~S.},~\bibinfo{author}{Hazan,~Y.}
  \& \bibinfo{author}{Rosenthal,~A.}
\newblock \bibinfo{title}{Single pixel imaging at megahertz switching rates via
  cyclic hadamard masks}.
\newblock \emph{\bibinfo{journal}{Nature communications}}
  \textbf{\bibinfo{volume}{12}}, \bibinfo{pages}{4516} (\bibinfo{year}{2021}).

\bibitem{kanno2020high}
\bibinfo{author}{Kanno,~H.},~\bibinfo{author}{Mikami,~H.} \&
  \bibinfo{author}{Goda,~K.}
\newblock \bibinfo{title}{High-speed single-pixel imaging by
  frequency-time-division multiplexing}.
\newblock \emph{\bibinfo{journal}{Optics Letters}}
  \textbf{\bibinfo{volume}{45}}, \bibinfo{pages}{2339--2342}
  (\bibinfo{year}{2020}).

\bibitem{veeraraghavan2010coded}
\bibinfo{author}{Veeraraghavan,~A.},~\bibinfo{author}{Reddy,~D.} \&
  \bibinfo{author}{Raskar,~R.}
\newblock \bibinfo{title}{Coded strobing photography: Compressive sensing of
  high speed periodic videos}.
\newblock \emph{\bibinfo{journal}{IEEE Transactions on Pattern Analysis and
  Machine Intelligence}} \textbf{\bibinfo{volume}{33}},
  \bibinfo{pages}{671--686} (\bibinfo{year}{2010}).

\bibitem{tian2015computational}
\bibinfo{author}{Tian,~L.}~et~al.
\newblock \bibinfo{title}{Computational illumination for high-speed in vitro
  fourier ptychographic microscopy}.
\newblock \emph{\bibinfo{journal}{Optica}} \textbf{\bibinfo{volume}{2}},
  \bibinfo{pages}{904--911} (\bibinfo{year}{2015}).

\bibitem{guo2026motion}
\bibinfo{author}{Guo,~Z.},~\bibinfo{author}{Shi,~D.} \&
  \bibinfo{author}{Wang,~Y.}
\newblock \bibinfo{title}{Motion-enhanced resolution in dynamic single-pixel
  imaging}.
\newblock \emph{\bibinfo{journal}{Optics Express}}
  \textbf{\bibinfo{volume}{34}}, \bibinfo{pages}{5558--5577}
  (\bibinfo{year}{2026}).

\bibitem{shao2026multichannel}
\bibinfo{author}{Shao,~C.},~\bibinfo{author}{Cao,~Y.},~\bibinfo{author}{Li,~S.},~\bibinfo{author}{Yao,~X.-R.}
  \& \bibinfo{author}{Zhao,~Q.}
\newblock \bibinfo{title}{Multichannel multicentroid motion-compensated single
  pixel imaging of a 2d arbitrarily moving rigid-body target}.
\newblock \emph{\bibinfo{journal}{Communications Engineering}}
  \textbf{\bibinfo{volume}{5}}, \bibinfo{pages}{61} (\bibinfo{year}{2026}).

\bibitem{phillips2017adaptive}
\bibinfo{author}{Phillips,~D.~B.}~et~al.
\newblock \bibinfo{title}{Adaptive foveated single-pixel imaging with dynamic
  supersampling}.
\newblock \emph{\bibinfo{journal}{Science advances}}
  \textbf{\bibinfo{volume}{3}}, \bibinfo{pages}{e1601782}
  (\bibinfo{year}{2017}).

\bibitem{he2018ghost}
\bibinfo{author}{He,~Y.}~et~al.
\newblock \bibinfo{title}{Ghost imaging based on deep learning}.
\newblock \emph{\bibinfo{journal}{Scientific reports}}
  \textbf{\bibinfo{volume}{8}}, \bibinfo{pages}{6469} (\bibinfo{year}{2018}).

\bibitem{peng2025large}
\bibinfo{author}{Peng,~L.},~\bibinfo{author}{Xie,~S.},~\bibinfo{author}{Lu,~H.}
  \& \bibinfo{author}{Bian,~L.}
\newblock \bibinfo{title}{Large-scale single-pixel imaging and sensing}.
\newblock \emph{\bibinfo{journal}{Advanced Photonics Nexus}}
  \textbf{\bibinfo{volume}{4}}, \bibinfo{pages}{026010--026010}
  (\bibinfo{year}{2025}).

\bibitem{cao2024neural}
\bibinfo{author}{Cao,~R.},~\bibinfo{author}{Divekar,~N.~S.},~\bibinfo{author}{Nunez,~J.~K.},~\bibinfo{author}{Upadhyayula,~S.}
  \& \bibinfo{author}{Waller,~L.}
\newblock \bibinfo{title}{Neural space--time model for dynamic multi-shot
  imaging}.
\newblock \emph{\bibinfo{journal}{Nature Methods}}
  \textbf{\bibinfo{volume}{21}}, \bibinfo{pages}{2336--2341}
  (\bibinfo{year}{2024}).

\bibitem{feng2023neuws}
\bibinfo{author}{Feng,~B.~Y.}~et~al.
\newblock \bibinfo{title}{Neuws: Neural wavefront shaping for guidestar-free
  imaging through static and dynamic scattering media}.
\newblock \emph{\bibinfo{journal}{Science Advances}}
  \textbf{\bibinfo{volume}{9}}, \bibinfo{pages}{eadg4671}
  (\bibinfo{year}{2023}).

\bibitem{jeong2021self}
\bibinfo{author}{Jeong,~Y.}~et~al.
\newblock \bibinfo{title}{Self-calibrating neural radiance fields}.
\newblock In \emph{\bibinfo{booktitle}{Proceedings of the IEEE/CVF
  international conference on computer vision}}, \bibinfo{pages}{5846--5854}
  (\bibinfo{year}{2021}).

\bibitem{sun2026neotf}
\bibinfo{author}{Sun,~Y.} \& \bibinfo{author}{Xia,~F.}
\newblock \bibinfo{title}{Neotf: guidestar-free neural representation for
  broadband dynamic imaging through scattering}.
\newblock \emph{\bibinfo{journal}{Advanced Photonics}}
  \textbf{\bibinfo{volume}{8}}, \bibinfo{pages}{036007} (\bibinfo{year}{2026}).

\bibitem{kang2024coordinate}
\bibinfo{author}{Kang,~I.},~\bibinfo{author}{Zhang,~Q.},~\bibinfo{author}{Yu,~S.~X.}
  \& \bibinfo{author}{Ji,~N.}
\newblock \bibinfo{title}{Coordinate-based neural representations for
  computational adaptive optics in widefield microscopy}.
\newblock \emph{\bibinfo{journal}{Nature Machine Intelligence}}
  \textbf{\bibinfo{volume}{6}}, \bibinfo{pages}{714--725}
  (\bibinfo{year}{2024}).

\bibitem{sun2021deep}
\bibinfo{author}{Sun,~H.} \& \bibinfo{author}{Bouman,~K.~L.}
\newblock \bibinfo{title}{Deep probabilistic imaging: Uncertainty
  quantification and multi-modal solution characterization for computational
  imaging}.
\newblock In \emph{\bibinfo{booktitle}{Proceedings of the AAAI conference on
  artificial intelligence}}, vol.~\bibinfo{volume}{35},
  \bibinfo{pages}{2628--2637} (\bibinfo{year}{2021}).

\bibitem{liu2022recovery}
\bibinfo{author}{Liu,~R.},~\bibinfo{author}{Sun,~Y.},~\bibinfo{author}{Zhu,~J.},~\bibinfo{author}{Tian,~L.}
  \& \bibinfo{author}{Kamilov,~U.~S.}
\newblock \bibinfo{title}{Recovery of continuous 3d refractive index maps from
  discrete intensity-only measurements using neural fields}.
\newblock \emph{\bibinfo{journal}{Nature Machine Intelligence}}
  \textbf{\bibinfo{volume}{4}}, \bibinfo{pages}{781--791}
  (\bibinfo{year}{2022}).

\bibitem{wang2026video}
\bibinfo{author}{Wang,~R.}~et~al.
\newblock \bibinfo{title}{Video-rate gigapixel ptychography via space-time
  neural field representations}.
\newblock \emph{\bibinfo{journal}{Nature Communications}}
  \textbf{\bibinfo{volume}{17}}, \bibinfo{pages}{8149} (\bibinfo{year}{2026}).

\bibitem{kim2025space}
\bibinfo{author}{Kim,~J.} \& \bibinfo{author}{Chowdhury,~S.}
\newblock \bibinfo{title}{Space-time inverse-scattering of translation-based
  motion}.
\newblock \emph{\bibinfo{journal}{Optica}} \textbf{\bibinfo{volume}{12}},
  \bibinfo{pages}{643--653} (\bibinfo{year}{2025}).

\bibitem{gao2026model}
\bibinfo{author}{Gao,~Y.} \& \bibinfo{author}{Cao,~L.}
\newblock \bibinfo{title}{Model-based deep learning enables time-resolved
  computational microscopy}.
\newblock \emph{\bibinfo{journal}{PhotoniX}} \textbf{\bibinfo{volume}{7}},
  \bibinfo{pages}{3} (\bibinfo{year}{2026}).

\bibitem{yi2026high}
\bibinfo{author}{Yi,~C.}~et~al.
\newblock \bibinfo{title}{High-fidelity generalizable light-field
  reconstruction of biological dynamics with physics-informed meta neural
  representation}.
\newblock \emph{\bibinfo{journal}{Nature Communications}}
  (\bibinfo{year}{2026}).

\bibitem{xie2024wavemo}
\bibinfo{author}{Xie,~M.}~et~al.
\newblock \bibinfo{title}{Wavemo: Learning wavefront modulations to see through
  scattering}.
\newblock In \emph{\bibinfo{booktitle}{2024 IEEE/CVF Conference on Computer
  Vision and Pattern Recognition (CVPR)}}, \bibinfo{pages}{25276--25285}
  (\bibinfo{organization}{IEEE}, \bibinfo{year}{2024}).

\bibitem{kang2026adaptive}
\bibinfo{author}{Kang,~I.}~et~al.
\newblock \bibinfo{title}{Adaptive optical correction for in vivo two-photon
  fluorescence microscopy with neural fields}.
\newblock \emph{\bibinfo{journal}{Nature Methods}} \bibinfo{pages}{1--10}
  (\bibinfo{year}{2026}).

\bibitem{bertolotti2022imaging}
\bibinfo{author}{Bertolotti,~J.} \& \bibinfo{author}{Katz,~O.}
\newblock \bibinfo{title}{Imaging in complex media}.
\newblock \emph{\bibinfo{journal}{Nature Physics}}
  \textbf{\bibinfo{volume}{18}}, \bibinfo{pages}{1008--1017}
  (\bibinfo{year}{2022}).

\bibitem{hui2024microdiffusion}
\bibinfo{author}{Hui,~M.},~\bibinfo{author}{Wei,~Z.},~\bibinfo{author}{Zhu,~H.},~\bibinfo{author}{Xia,~F.}
  \& \bibinfo{author}{Zhou,~Y.}
\newblock \bibinfo{title}{Microdiffusion: Implicit representation-guided
  diffusion for 3d reconstruction from limited 2d microscopy projections}.
\newblock In \emph{\bibinfo{booktitle}{2024 IEEE/CVF Conference on Computer
  Vision and Pattern Recognition (CVPR)}}, \bibinfo{pages}{11460--11469}
  (\bibinfo{organization}{IEEE}, \bibinfo{year}{2024}).

\bibitem{shen2022nerp}
\bibinfo{author}{Shen,~L.},~\bibinfo{author}{Pauly,~J.} \&
  \bibinfo{author}{Xing,~L.}
\newblock \bibinfo{title}{Nerp: implicit neural representation learning with
  prior embedding for sparsely sampled image reconstruction}.
\newblock \emph{\bibinfo{journal}{IEEE transactions on neural networks and
  learning systems}} \textbf{\bibinfo{volume}{35}}, \bibinfo{pages}{770--782}
  (\bibinfo{year}{2022}).

\bibitem{zha2022naf}
\bibinfo{author}{Zha,~R.},~\bibinfo{author}{Zhang,~Y.} \&
  \bibinfo{author}{Li,~H.}
\newblock \bibinfo{title}{Naf: neural attenuation fields for sparse-view cbct
  reconstruction}.
\newblock In \emph{\bibinfo{booktitle}{International conference on medical
  image computing and computer-assisted intervention}},
  \bibinfo{pages}{442--452} (\bibinfo{organization}{Springer},
  \bibinfo{year}{2022}).

\bibitem{peng2021neural}
\bibinfo{author}{Peng,~S.}~et~al.
\newblock \bibinfo{title}{Neural body: Implicit neural representations with
  structured latent codes for novel view synthesis of dynamic humans}.
\newblock In \emph{\bibinfo{booktitle}{2021 IEEE/CVF conference on computer
  vision and pattern recognition (CVPR)}}, \bibinfo{pages}{9050--9059}
  (\bibinfo{organization}{IEEE}, \bibinfo{year}{2021}).

\bibitem{yuce2022structured}
\bibinfo{author}{Y{\"u}ce,~G.},~\bibinfo{author}{Ortiz-Jim{\'e}nez,~G.},~\bibinfo{author}{Besbinar,~B.}
  \& \bibinfo{author}{Frossard,~P.}
\newblock \bibinfo{title}{A structured dictionary perspective on implicit
  neural representations}.
\newblock In \emph{\bibinfo{booktitle}{2022 IEEE/CVF Conference on Computer
  Vision and Pattern Recognition (CVPR)}}, \bibinfo{pages}{19206--19216}
  (\bibinfo{organization}{IEEE}, \bibinfo{year}{2022}).

\bibitem{lu2020comprehensive}
\bibinfo{author}{Lu,~T.},~\bibinfo{author}{Qiu,~Z.},~\bibinfo{author}{Zhang,~Z.}
  \& \bibinfo{author}{Zhong,~J.}
\newblock \bibinfo{title}{Comprehensive comparison of single-pixel imaging
  methods}.
\newblock \emph{\bibinfo{journal}{Optics and Lasers in Engineering}}
  \textbf{\bibinfo{volume}{134}}, \bibinfo{pages}{106301}
  (\bibinfo{year}{2020}).

\bibitem{levin2011understanding}
\bibinfo{author}{Levin,~A.},~\bibinfo{author}{Weiss,~Y.},~\bibinfo{author}{Durand,~F.}
  \& \bibinfo{author}{Freeman,~W.~T.}
\newblock \bibinfo{title}{Understanding blind deconvolution algorithms}.
\newblock \emph{\bibinfo{journal}{IEEE transactions on pattern analysis and
  machine intelligence}} \textbf{\bibinfo{volume}{33}},
  \bibinfo{pages}{2354--2367} (\bibinfo{year}{2011}).

\bibitem{cao2025sample}
\bibinfo{author}{Cao,~R.},~\bibinfo{author}{Meng,~G.} \&
  \bibinfo{author}{Waller,~L.}
\newblock \bibinfo{title}{Sample motion for structured illumination
  fluorescence microscopy}.
\newblock \emph{\bibinfo{journal}{Optics Letters}}
  \textbf{\bibinfo{volume}{50}}, \bibinfo{pages}{4074--4077}
  (\bibinfo{year}{2025}).

\bibitem{litterio2025super}
\bibinfo{author}{Litterio,~G.},~\bibinfo{author}{Lizarazo-Ferro,~J.-D.},~\bibinfo{author}{Felzenszwalb,~P.}
  \& \bibinfo{author}{Zia,~R.}
\newblock \bibinfo{title}{Super-resolution with structured motion}.
\newblock In \emph{\bibinfo{booktitle}{2025 IEEE International Conference on
  Computational Photography (ICCP)}}, \bibinfo{pages}{1--13}
  (\bibinfo{organization}{IEEE}, \bibinfo{year}{2025}).

\bibitem{candes2006robust}
\bibinfo{author}{Cand{\`e}s,~E.~J.},~\bibinfo{author}{Romberg,~J.} \&
  \bibinfo{author}{Tao,~T.}
\newblock \bibinfo{title}{Robust uncertainty principles: Exact signal
  reconstruction from highly incomplete frequency information}.
\newblock \emph{\bibinfo{journal}{IEEE Transactions on information theory}}
  \textbf{\bibinfo{volume}{52}}, \bibinfo{pages}{489--509}
  (\bibinfo{year}{2006}).

\bibitem{donoho2006compressed}
\bibinfo{author}{Donoho,~D.~L.}
\newblock \bibinfo{title}{Compressed sensing}.
\newblock \emph{\bibinfo{journal}{IEEE Transactions on information theory}}
  \textbf{\bibinfo{volume}{52}}, \bibinfo{pages}{1289--1306}
  (\bibinfo{year}{2006}).

\bibitem{zhang2017hadamard}
\bibinfo{author}{Zhang,~Z.},~\bibinfo{author}{Wang,~X.},~\bibinfo{author}{Zheng,~G.}
  \& \bibinfo{author}{Zhong,~J.}
\newblock \bibinfo{title}{Hadamard single-pixel imaging versus fourier
  single-pixel imaging}.
\newblock \emph{\bibinfo{journal}{Optics Express}}
  \textbf{\bibinfo{volume}{25}}, \bibinfo{pages}{19619--19639}
  (\bibinfo{year}{2017}).

\bibitem{lopez2022efficient}
\bibinfo{author}{L{\'o}pez-Garc{\'\i}a,~L.}~et~al.
\newblock \bibinfo{title}{Efficient ordering of the hadamard basis for single
  pixel imaging}.
\newblock \emph{\bibinfo{journal}{Optics Express}}
  \textbf{\bibinfo{volume}{30}}, \bibinfo{pages}{13714--13732}
  (\bibinfo{year}{2022}).

\bibitem{tobon2025hadamard}
\bibinfo{author}{Tob{\'o}n-Maya,~H.}~et~al.
\newblock \bibinfo{title}{Hadamard based single-pixel microscopy using
  sensor-less adaptive optics supported by multi-actuator adaptive lens}.
\newblock \emph{\bibinfo{journal}{Nature Communications}}
  \textbf{\bibinfo{volume}{16}}, \bibinfo{pages}{10933} (\bibinfo{year}{2025}).

\bibitem{beck2009fast}
\bibinfo{author}{Beck,~A.} \& \bibinfo{author}{Teboulle,~M.}
\newblock \bibinfo{title}{A fast iterative shrinkage-thresholding algorithm for
  linear inverse problems}.
\newblock \emph{\bibinfo{journal}{SIAM journal on imaging sciences}}
  \textbf{\bibinfo{volume}{2}}, \bibinfo{pages}{183--202}
  (\bibinfo{year}{2009}).

\bibitem{sitzmann2020implicit}
\bibinfo{author}{Sitzmann,~V.},~\bibinfo{author}{Martel,~J.},~\bibinfo{author}{Bergman,~A.},~\bibinfo{author}{Lindell,~D.}
  \& \bibinfo{author}{Wetzstein,~G.}
\newblock \bibinfo{title}{Implicit neural representations with periodic
  activation functions}.
\newblock \emph{\bibinfo{journal}{Advances in neural information processing
  systems}} \textbf{\bibinfo{volume}{33}}, \bibinfo{pages}{7462--7473}
  (\bibinfo{year}{2020}).

\bibitem{yu2024scaling}
\bibinfo{author}{Yu,~F.}~et~al.
\newblock \bibinfo{title}{Scaling up to excellence: Practicing model scaling
  for photo-realistic image restoration in the wild}.
\newblock In \emph{\bibinfo{booktitle}{Proceedings of the IEEE/CVF conference
  on computer vision and pattern recognition}}, \bibinfo{pages}{25669--25680}
  (\bibinfo{year}{2024}).

\bibitem{universityoftokyo2018growing}
\bibinfo{author}{{University of Tokyo}}.
\newblock \bibinfo{title}{Growing a brain}.
\newblock
  \bibinfo{howpublished}{\url{https://www.u-tokyo.ac.jp/focus/en/press/z0508_00020.html}}
  (\bibinfo{year}{2018}).
\newblock \bibinfo{note}{Accessed: 2018-12-17}.

\bibitem{liang2021swinir}
\bibinfo{author}{Liang,~J.}~et~al.
\newblock \bibinfo{title}{Swinir: Image restoration using swin transformer}.
\newblock In \emph{\bibinfo{booktitle}{Proceedings of the IEEE/CVF
  international conference on computer vision}}, \bibinfo{pages}{1833--1844}
  (\bibinfo{year}{2021}).

\bibitem{jaderberg2015spatial}
\bibinfo{author}{Jaderberg,~M.},~\bibinfo{author}{Simonyan,~K.},~\bibinfo{author}{Zisserman,~A.}~et~al.
\newblock \bibinfo{title}{Spatial transformer networks}.
\newblock \emph{\bibinfo{journal}{Advances in neural information processing
  systems}} \textbf{\bibinfo{volume}{28}} (\bibinfo{year}{2015}).

\bibitem{soldevila2016computational}
\bibinfo{author}{Soldevila,~F.}~et~al.
\newblock \bibinfo{title}{Computational imaging with a balanced detector}.
\newblock \emph{\bibinfo{journal}{Scientific Reports}}
  \textbf{\bibinfo{volume}{6}}, \bibinfo{pages}{29181} (\bibinfo{year}{2016}).

\bibitem{mildenhall2021nerf}
\bibinfo{author}{Mildenhall,~B.}~et~al.
\newblock \bibinfo{title}{Nerf: Representing scenes as neural radiance fields
  for view synthesis}.
\newblock \emph{\bibinfo{journal}{Communications of the ACM}}
  \textbf{\bibinfo{volume}{65}}, \bibinfo{pages}{99--106}
  (\bibinfo{year}{2021}).

\bibitem{tancik2020fourier}
\bibinfo{author}{Tancik,~M.}~et~al.
\newblock \bibinfo{title}{Fourier features let networks learn high frequency
  functions in low dimensional domains}.
\newblock \emph{\bibinfo{journal}{Advances in neural information processing
  systems}} \textbf{\bibinfo{volume}{33}}, \bibinfo{pages}{7537--7547}
  (\bibinfo{year}{2020}).

\bibitem{lin2021barf}
\bibinfo{author}{Lin,~C.-H.},~\bibinfo{author}{Ma,~W.-C.},~\bibinfo{author}{Torralba,~A.}
  \& \bibinfo{author}{Lucey,~S.}
\newblock \bibinfo{title}{Barf: Bundle-adjusting neural radiance fields}.
\newblock In \emph{\bibinfo{booktitle}{2021 IEEE/CVF International Conference
  on Computer Vision (ICCV)}}, \bibinfo{pages}{5721--5731}
  (\bibinfo{organization}{IEEE}, \bibinfo{year}{2021}).

\bibitem{chambolle2004algorithm}
\bibinfo{author}{Chambolle,~A.}
\newblock \bibinfo{title}{An algorithm for total variation minimization and
  applications}.
\newblock \emph{\bibinfo{journal}{Journal of Mathematical imaging and vision}}
  \textbf{\bibinfo{volume}{20}}, \bibinfo{pages}{89--97}
  (\bibinfo{year}{2004}).

\bibitem{li2013efficient}
\bibinfo{author}{Li,~C.},~\bibinfo{author}{Yin,~W.},~\bibinfo{author}{Jiang,~H.}
  \& \bibinfo{author}{Zhang,~Y.}
\newblock \bibinfo{title}{An efficient augmented lagrangian method with
  applications to total variation minimization}.
\newblock \emph{\bibinfo{journal}{Computational Optimization and Applications}}
  \textbf{\bibinfo{volume}{56}}, \bibinfo{pages}{507--530}
  (\bibinfo{year}{2013}).

\bibitem{wang2004image}
\bibinfo{author}{Wang,~Z.},~\bibinfo{author}{Bovik,~A.~C.},~\bibinfo{author}{Sheikh,~H.~R.}
  \& \bibinfo{author}{Simoncelli,~E.~P.}
\newblock \bibinfo{title}{Image quality assessment: from error visibility to
  structural similarity}.
\newblock \emph{\bibinfo{journal}{IEEE transactions on image processing}}
  \textbf{\bibinfo{volume}{13}}, \bibinfo{pages}{600--612}
  (\bibinfo{year}{2004}).

\bibitem{zhang2018unreasonable}
\bibinfo{author}{Zhang,~R.},~\bibinfo{author}{Isola,~P.},~\bibinfo{author}{Efros,~A.~A.},~\bibinfo{author}{Shechtman,~E.}
  \& \bibinfo{author}{Wang,~O.}
\newblock \bibinfo{title}{The unreasonable effectiveness of deep features as a
  perceptual metric}.
\newblock In \emph{\bibinfo{booktitle}{Proceedings of the IEEE conference on
  computer vision and pattern recognition}}, \bibinfo{pages}{586--595}
  (\bibinfo{year}{2018}).

\bibitem{nieuwenhuizen2013measuring}
\bibinfo{author}{Nieuwenhuizen,~R.~P.}~et~al.
\newblock \bibinfo{title}{Measuring image resolution in optical nanoscopy}.
\newblock \emph{\bibinfo{journal}{Nature methods}}
  \textbf{\bibinfo{volume}{10}}, \bibinfo{pages}{557--562}
  (\bibinfo{year}{2013}).

\bibitem{koho2019fourier}
\bibinfo{author}{Koho,~S.}~et~al.
\newblock \bibinfo{title}{Fourier ring correlation simplifies image restoration
  in fluorescence microscopy}.
\newblock \emph{\bibinfo{journal}{Nature communications}}
  \textbf{\bibinfo{volume}{10}}, \bibinfo{pages}{3103} (\bibinfo{year}{2019}).

\end{thebibliography}


\begin{thebibliography}{9}%
\makeatletter
\providecommand \@ifxundefined [1]{%
 \@ifx{#1\undefined}
}%
\providecommand \@ifnum [1]{%
 \ifnum #1\expandafter \@firstoftwo
 \else \expandafter \@secondoftwo
 \fi
}%
\providecommand \@ifx [1]{%
 \ifx #1\expandafter \@firstoftwo
 \else \expandafter \@secondoftwo
 \fi
}%
\providecommand \natexlab [1]{#1}%
\providecommand \enquote  [1]{``#1''}%
\providecommand \bibnamefont  [1]{#1}%
\providecommand \bibfnamefont [1]{#1}%
\providecommand \citenamefont [1]{#1}%
\providecommand \href@noop [0]{\@secondoftwo}%
\providecommand \href [0]{\begingroup \@sanitize@url \@href}%
\providecommand \@href[1]{\@@startlink{#1}\@@href}%
\providecommand \@@href[1]{\endgroup#1\@@endlink}%
\providecommand \@sanitize@url [0]{\catcode `\\12\catcode `\$12\catcode
  `\&12\catcode `\#12\catcode `\^12\catcode `\_12\catcode `\%12\relax}%
\providecommand \@@startlink[1]{}%
\providecommand \@@endlink[0]{}%
\providecommand \url  [0]{\begingroup\@sanitize@url \@url }%
\providecommand \@url [1]{\endgroup\@href {#1}{\urlprefix }}%
\providecommand \urlprefix  [0]{URL }%
\providecommand \Eprint [0]{\href }%
\providecommand \doibase [0]{https://doi.org/}%
\providecommand \selectlanguage [0]{\@gobble}%
\providecommand \bibinfo  [0]{\@secondoftwo}%
\providecommand \bibfield  [0]{\@secondoftwo}%
\providecommand \translation [1]{[#1]}%
\providecommand \BibitemOpen [0]{}%
\providecommand \bibitemStop [0]{}%
\providecommand \bibitemNoStop [0]{.\EOS\space}%
\providecommand \EOS [0]{\spacefactor3000\relax}%
\providecommand \BibitemShut  [1]{\csname bibitem#1\endcsname}%
\let\auto@bib@innerbib\@empty
\bibitem [{\citenamefont {{University of
  Tokyo}}(2018)}]{supp:universityoftokyo2018growing}%
  \BibitemOpen
  \bibfield  {author} {\bibinfo {author} {\bibnamefont {{University of
  Tokyo}}},\ }\href@noop {} {\bibinfo {title} {Growing a brain}},\ \bibinfo
  {howpublished}
  {\url{https://www.u-tokyo.ac.jp/focus/en/press/z0508_00020.html}} (\bibinfo
  {year} {2018}),\ \bibinfo {note} {accessed: 2018-12-17}\BibitemShut {NoStop}%
\bibitem [{\citenamefont {Monin}\ \emph {et~al.}(2021)\citenamefont {Monin},
  \citenamefont {Hahamovich},\ and\ \citenamefont
  {Rosenthal}}]{supp:monin2021single}%
  \BibitemOpen
  \bibfield  {author} {\bibinfo {author} {\bibfnamefont {S.}~\bibnamefont
  {Monin}}, \bibinfo {author} {\bibfnamefont {E.}~\bibnamefont {Hahamovich}},\
  and\ \bibinfo {author} {\bibfnamefont {A.}~\bibnamefont {Rosenthal}},\
  }\href@noop {} {\bibfield  {journal} {\bibinfo  {journal} {Scientific
  Reports}\ }\textbf {\bibinfo {volume} {11}},\ \bibinfo {pages} {7712}
  (\bibinfo {year} {2021})}\BibitemShut {NoStop}%
\bibitem [{\citenamefont {Guo}\ \emph {et~al.}(2025)\citenamefont {Guo},
  \citenamefont {Meng}, \citenamefont {Shi}, \citenamefont {Zha}, \citenamefont
  {Yang}, \citenamefont {Huang}, \citenamefont {Chen},\ and\ \citenamefont
  {Wang}}]{supp:guo2025fast}%
  \BibitemOpen
  \bibfield  {author} {\bibinfo {author} {\bibfnamefont {Z.}~\bibnamefont
  {Guo}}, \bibinfo {author} {\bibfnamefont {W.}~\bibnamefont {Meng}}, \bibinfo
  {author} {\bibfnamefont {D.}~\bibnamefont {Shi}}, \bibinfo {author}
  {\bibfnamefont {L.}~\bibnamefont {Zha}}, \bibinfo {author} {\bibfnamefont
  {W.}~\bibnamefont {Yang}}, \bibinfo {author} {\bibfnamefont {J.}~\bibnamefont
  {Huang}}, \bibinfo {author} {\bibfnamefont {Y.}~\bibnamefont {Chen}},\ and\
  \bibinfo {author} {\bibfnamefont {Y.}~\bibnamefont {Wang}},\ }\href@noop {}
  {\bibfield  {journal} {\bibinfo  {journal} {Optics Communications}\ }\textbf
  {\bibinfo {volume} {583}},\ \bibinfo {pages} {131771} (\bibinfo {year}
  {2025})}\BibitemShut {NoStop}%
\bibitem [{\citenamefont {Gavant}\ \emph {et~al.}(2011)\citenamefont {Gavant},
  \citenamefont {Alacoque}, \citenamefont {Dupret},\ and\ \citenamefont
  {David}}]{gavant2011physiological}%
  \BibitemOpen
  \bibfield  {author} {\bibinfo {author} {\bibfnamefont {F.}~\bibnamefont
  {Gavant}}, \bibinfo {author} {\bibfnamefont {L.}~\bibnamefont {Alacoque}},
  \bibinfo {author} {\bibfnamefont {A.}~\bibnamefont {Dupret}},\ and\ \bibinfo
  {author} {\bibfnamefont {D.}~\bibnamefont {David}},\ }in\ \href@noop {}
  {\emph {\bibinfo {booktitle} {SENSORS, 2011 IEEE}}}\ (\bibinfo {organization}
  {IEEE},\ \bibinfo {year} {2011})\ pp.\ \bibinfo {pages}
  {1461--1464}\BibitemShut {NoStop}%
\bibitem [{\citenamefont {Usdin}(1995)}]{usdin1995discrete}%
  \BibitemOpen
  \bibfield  {author} {\bibinfo {author} {\bibfnamefont {N.~J.}\ \bibnamefont
  {Usdin}},\ }in\ \href@noop {} {\emph {\bibinfo {booktitle} {Proceedings of
  the IEEE}}},\ Vol.~\bibinfo {volume} {83}\ (\bibinfo {year}
  {1995})\BibitemShut {NoStop}%
\bibitem [{\citenamefont {Hitczenko}\ and\ \citenamefont
  {Kwapie{\'n}}(1994)}]{hitczenko1994rademacher}%
  \BibitemOpen
  \bibfield  {author} {\bibinfo {author} {\bibfnamefont {P.}~\bibnamefont
  {Hitczenko}}\ and\ \bibinfo {author} {\bibfnamefont {S.}~\bibnamefont
  {Kwapie{\'n}}},\ }in\ \href@noop {} {\emph {\bibinfo {booktitle} {Probability
  in Banach spaces, 9}}}\ (\bibinfo  {publisher} {Springer},\ \bibinfo {year}
  {1994})\ pp.\ \bibinfo {pages} {31--36}\BibitemShut {NoStop}%
\bibitem [{\citenamefont {Denk}\ \emph {et~al.}(1990)\citenamefont {Denk},
  \citenamefont {Strickler},\ and\ \citenamefont {Webb}}]{denk1990two}%
  \BibitemOpen
  \bibfield  {author} {\bibinfo {author} {\bibfnamefont {W.}~\bibnamefont
  {Denk}}, \bibinfo {author} {\bibfnamefont {J.~H.}\ \bibnamefont
  {Strickler}},\ and\ \bibinfo {author} {\bibfnamefont {W.~W.}\ \bibnamefont
  {Webb}},\ }\href@noop {} {\bibfield  {journal} {\bibinfo  {journal}
  {Science}\ }\textbf {\bibinfo {volume} {248}},\ \bibinfo {pages} {73}
  (\bibinfo {year} {1990})}\BibitemShut {NoStop}%
\bibitem [{\citenamefont {Wang}\ and\ \citenamefont
  {Gao}(2014)}]{wang2014photoacoustic}%
  \BibitemOpen
  \bibfield  {author} {\bibinfo {author} {\bibfnamefont {L.~V.}\ \bibnamefont
  {Wang}}\ and\ \bibinfo {author} {\bibfnamefont {L.}~\bibnamefont {Gao}},\
  }\href@noop {} {\bibfield  {journal} {\bibinfo  {journal} {Annual review of
  biomedical engineering}\ }\textbf {\bibinfo {volume} {16}},\ \bibinfo {pages}
  {155} (\bibinfo {year} {2014})}\BibitemShut {NoStop}%
\bibitem [{\citenamefont {Tancik}\ \emph {et~al.}(2020)\citenamefont {Tancik},
  \citenamefont {Srinivasan}, \citenamefont {Mildenhall}, \citenamefont
  {Fridovich-Keil}, \citenamefont {Raghavan}, \citenamefont {Singhal},
  \citenamefont {Ramamoorthi}, \citenamefont {Barron},\ and\ \citenamefont
  {Ng}}]{supp:tancik2020fourier}%
  \BibitemOpen
  \bibfield  {author} {\bibinfo {author} {\bibfnamefont {M.}~\bibnamefont
  {Tancik}}, \bibinfo {author} {\bibfnamefont {P.}~\bibnamefont {Srinivasan}},
  \bibinfo {author} {\bibfnamefont {B.}~\bibnamefont {Mildenhall}}, \bibinfo
  {author} {\bibfnamefont {S.}~\bibnamefont {Fridovich-Keil}}, \bibinfo
  {author} {\bibfnamefont {N.}~\bibnamefont {Raghavan}}, \bibinfo {author}
  {\bibfnamefont {U.}~\bibnamefont {Singhal}}, \bibinfo {author} {\bibfnamefont
  {R.}~\bibnamefont {Ramamoorthi}}, \bibinfo {author} {\bibfnamefont
  {J.}~\bibnamefont {Barron}},\ and\ \bibinfo {author} {\bibfnamefont
  {R.}~\bibnamefont {Ng}},\ }\href@noop {} {\bibfield  {journal} {\bibinfo
  {journal} {Advances in neural information processing systems}\ }\textbf
  {\bibinfo {volume} {33}},\ \bibinfo {pages} {7537} (\bibinfo {year}
  {2020})}\BibitemShut {NoStop}%
\end{thebibliography}

\setcounter{section}{0}
\setcounter{figure}{0}
\setcounter{table}{0}
\setcounter{equation}{0}
\renewcommand{\thesection}{S\arabic{section}}
\renewcommand{\theequation}{S\arabic{equation}}
\renewcommand{\theHsection}{supp.\arabic{section}}
\renewcommand{\theHfigure}{supp.\arabic{figure}}
\renewcommand{\theHtable}{supp.\arabic{table}}
\renewcommand{\theHequation}{supp.\arabic{equation}}
\renewcommand{\figurename}{Supplementary Fig.}
\renewcommand{\tablename}{Supplementary Table}

\addtocontents{toc}{\protect\showSupplementaryContents}
\pdfbookmark[0]{Supplementary Information}{supplementary-information}
\begin{center}
  {\Large\bfseries Supplementary Information\par}
\end{center}
\tableofcontents
\clearpage

\section{Experimental setup}
\label{sec:supp_setup}
\begin{figure}[ht]
\centering
\includegraphics[width=0.7\linewidth]{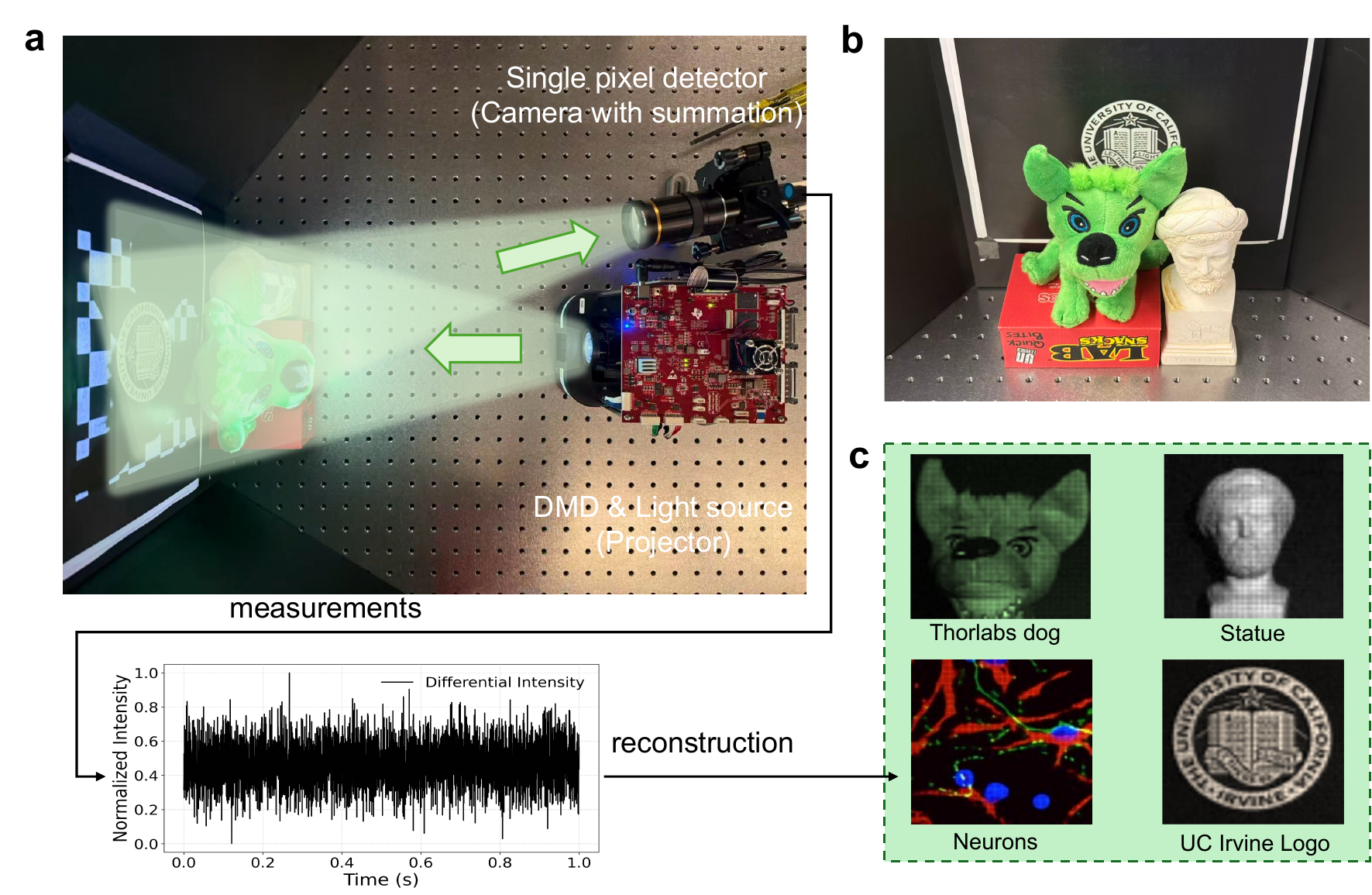}
\caption{\textbf{Experimental setup and imaging targets.}
\textbf{(a)} Photo of the custom-built single-pixel imaging setup. A DLP projector evaluation module was used as both the illumination source and spatial modulation device. Binary patterns were projected onto the target plane, and the reflected signal was collected by a camera-based emulated bucket detector.
\textbf{(b)} Photo of several physical imaging targets, including 3D objects such as Thorlabs dog plush toy and a statue and a 2D object of a printed UC Irvine logo.
\textbf{(c)} Representative reconstructed images, including the Thorlabs dog plush toy image, a statue image, a multicolor fluorescence image of mouse brain cells, and a UC Irvine logo image.}
\label{fig:supp_setup}
\end{figure}

Supplementary Fig.~\ref{fig:supp_setup} shows photographs of the single-pixel imaging system designed and built for this work. It consists of three components: a two-dimensional patterned illumination component, the object being imaged, and a detection component.  For patterned illumination, we used a programmable projector evaluation module (DLPDLCR471TPEVM, Texas Instruments, Inc.) both to illuminate the scene (via its built-in LED) and to spatially modulate the light (via its built-in DMD). The projector was operated in projector mode at its native resolution of $1920\times1080$ pixels and was driven with user-defined binary patterns. The projected field of view on the target plane was approximately $34~\mathrm{cm}\times19~\mathrm{cm}$. For all experiments, we limited the active modulation area to a square region, with a physical size of approximately $9.5~\mathrm{cm}\times9.5~\mathrm{cm}$. The distance from the projector to the target plane is $30~\mathrm{cm}$. The experimental imaging targets (Supplementary Fig. \ref{fig:supp_setup}b-c) included two three-dimensional objects, a plush toy of the Thorlabs dog mascot and a statue, together with two printed image targets: a multicolor fluorescence microscopy image of mouse brain cells \citesupp{supp:universityoftokyo2018growing} and a UC Irvine logo. These targets provided a range of spatial structures and contrast levels, including smooth grayscale features, object boundaries, high-contrast text and edges, and fine multicolor microscopy structures.  For the detection, the reflected light from the target was collected using single-pixel (bucket) detection scheme. Such scheme is implemented by summing all pixels within a region-of-interest within a camera (Basler, monochromatic, acA640-750um). The detector is equipped with a zoom lens (C-mount, 8--50 mm) placed $35~\mathrm{cm}$ from the object plane. 

\section{Controllable Dynamic scene generation}
\label{sec:dynamicscene}

Quantitative evaluation of dynamic imaging methods is challenging because the exact object trajectory during acquisition is often difficult to measure accurately. Previous dynamic single-pixel imaging studies have commonly generated controlled motion by physically translating or rotating the target, or have used DMD-based patterns to estimate the motion of moving objects~\citesupp{supp:monin2021single,supp:guo2025fast}. In these experiments, mechanical positioning, vibration, and synchronization can introduce uncertainty in the true relative motion between the object and the modulation patterns.

For a more controlled proof-of-concept evaluation, we kept the physical target stationary and digitally translated and/or rotated each projected modulation pattern according to a predefined in-plane trajectory. Because single-pixel image formation depends on the relative position between the object and the modulation pattern, this procedure emulates object--pattern relative motion while providing a precisely prescribed trajectory for quantitative validation. It also allows motion-free and motion-corrupted measurements to be acquired using the same physical target and optical configuration.

To generate smooth and reproducible motion trajectories, we independently synthesized the translational and rotational components using a power spectral density (PSD)-based filtering approach. This design is motivated by stochastic camera-shake models that characterize hand tremor through its temporal and spectral properties~\citesupp{gavant2011physiological}, while the trajectory generation follows established frequency-domain methods for synthesizing stochastic processes with prescribed spectral characteristics~\citesupp{usdin1995discrete}. Specifically, we defined the frequency content of each trajectory using the following PSD:

\[
P(f)=\frac{1}{1+(f/f_c)^4}
\exp\left[-\frac{(f-f_c)^2}{2\sigma_f^2}\right],
\]

where $P(f)$ denotes the relative power of the motion trajectory at temporal frequency (f), $f_c$ and $\sigma_f$ denote the center frequency and bandwidth of the PSD, respectively. The trajectory signals were generated at a sampling frequency of 22,000 Hz. The filtered signals were transformed back into the time domain using the inverse Fourier transform, followed by additional Gaussian smoothing to suppress high-frequency fluctuations. Each trajectory component was then offset to start at zero and normalized to a prescribed maximum absolute displacement or rotation angle. This procedure produces smooth, temporally correlated trajectories with controllable spectral characteristics.

For reproducibility, we used a fixed random seed (42) for the PSD-based trajectory generation and independently generated the horizontal translation, vertical translation, and in-plane rotation. The trajectory length and motion amplitudes were configured according to the corresponding experiments in the main text. For Figs.~2b, 2c, and 3c, the maximum absolute displacement was set to 16 pixels along each axis, with a maximum rotation angle of $5^\circ$. The center frequency and bandwidth were set to 5 Hz and 2 Hz, respectively, for both translational and rotational components. For Fig.~3b, the same motion amplitudes were used, but the center frequency and bandwidth were set to 10 Hz and 4 Hz, respectively. For Figs.~4b and 4e, we used comparable in-plane motion conditions, with a maximum displacement of approximately 8 pixels per axis and a maximum rotation angle of approximately $2^\circ$ and the PSD-based trajectory was generated with a $32\times32$ modulation grid, 4096 samples for Figs.~4b (color neurons experiment) and 10240 samples for Figs.~4e (QRcode experiment), using a center frequency of 5 Hz and a bandwidth of 2 Hz for both translational and rotational components. The generated displacement and rotation samples were assigned to the projected patterns in acquisition order, with their temporal evolution during the experiment determined by the real system sampling closed-loop rate (see Sec~S3B).

\section{General Single-Pixel Measurement and Data Acquisition}
\label{sec:supp_acquisition}
\subsection{Patterned illumination and differential measurements}
In our single-pixel imaging experiments, we used Hadamard or random patterns, following the standard approach in conventional single-pixel imaging. In single-pixel imaging experiments (see Fig.~\ref{fig:stabilization}, Fig.~\ref{fig:motion_tracking}(b) and Fig.~\ref{fig:subpixel} in the main text), complementary binary patterns were used to obtain differential single-pixel measurements. Such differential measurements suppress the DC offset from ambient light, improving the effective signal-to-noise ratio, and enable a DMD with binary on/off ($0/1$) states to implement signed ($+1/-1$) sampling patterns. For each pattern $M_k$, the complementary pattern $\bar{M}_k$ was projected sequentially, and the differential bucket signal was computed as
\[
y_k = y_k^{+} - y_k^{-},
\]
where $y_k^{+}$ and $y_k^{-}$ denote the integrated responses for $M_k$ and $\bar{M}_k$, respectively. For dynamic imaging experiments under random point scanning mode (see Fig.~\ref{fig:motion_tracking}(c) in the main text), each measurement corresponded to a localized illumination pattern and was acquired using a single exposure without complementary subtraction.

For sub-pixel-resolved imaging experiments (Fig.~\ref{fig:subpixel}b and \ref{fig:subpixel}e), native $32\times32$ patterns were used to acquire motion-corrupted single-pixel measurements. NeuSPI used the estimated motion trajectory to form effective sub-pixel-shifted sampling patterns and reconstructed the scene on a $128\times128$ grid. A motion-free acquisition using native $128\times128$ patterns was collected as the high-resolution reference for quantitative evaluation only.

\subsection{Bucket-signal acquisition}
For each projected pattern, the pixel intensities in the acquired frame were summed over a fixed region of interest, $ y_k = \sum_{\mathbf{u}\in\Omega_{\mathrm{ROI}}} I_k(\mathbf{u})$,
where $I_k(\mathbf{u})$ is the camera image acquired for the $k$-th projected pattern and $\Omega_{\mathrm{ROI}}$ is the detector integration region. Only the resulting scalar measurement $y_k$ was used for reconstruction (the spatially resolved images were not used). Before each full data-acquisition cycle, we manually adjusted the lens focus and aperture, together with the detector exposure time, to balance signal-to-noise ratio, focus quality, and acquisition speed. Unless otherwise specified, the detector exposure time was set to $50~\mathrm{ms}$ for each measurement to ensure sufficient signal-noise-ratio in each measurement. The closed-loop rate for single-pixel imaging sampling is set to 6~Hz, limited by camera exposure and projector synchronization settings but it can be scaled to faster speed with faster illumination modulators and detectors which is part of the future direction of the project.

\section{Sampling Properties from Static to Dynamic Single-Pixel Imaging}
\label{sec:supp_sampling}

\subsection{Static single-pixel sampling: properties of random and Hadamard patterns}
\label{sec:secondorder}

We first revisit the static SPI setting to establish a reference for the sampling properties of illumination patterns in single-pixel imaging. This standard formulation provides a useful baseline for understanding how scene motion changes the effective sampling process, which we analyze in the following section. Let $\mathbf{o}\in\mathbb{R}^{N}$ denote the vectorized object, $\mathbf{y}\in\mathbb{R}^{K}$ the measured bucket signal, and $\boldsymbol{\eta}$ the measurement noise. For a static scene, the SPI forward model can be written as

\[
\mathbf{y} = \mathbf{A o} +\boldsymbol{\eta},
\]
where
\[
\mathbf{A} = \begin{bmatrix} \mathbf{m}_1^\top \\
\mathbf{m}_2^\top \\
\vdots \\
\mathbf{m}_K^\top
\end{bmatrix}
\in \mathbb{R}^{K\times N}
\]
is the sampling matrix and $\mathbf{m}_k\in\mathbb{R}^{N}$ is the vectorized modulation pattern used for the $k$-th measurement. In this simplified analysis, we assume that $K= N$.

A useful criterion for evaluating a sampling matrix is its Gram matrix,
\[
\mathbf{G} = \frac{1}{K}\mathbf{A}^\top \mathbf{A}.
\]

The Gram matrix measures the correlation between the measurement contribution profiles assigned to different spatial locations. If $\mathbf G$ is close to the identity matrix, then different spatial locations are weakly correlated in the measurement domain while all locations are sampled with comparable energy.

This property is desirable for SPI reconstruction for two related reasons. First, the least-squares reconstruction is better conditioned. When \(\mathbf{A}\) has full column rank, the static least-squares estimate is

\[
\hat{\mathbf{o}} = (\mathbf{A}^\top \mathbf{A})^{-1}\mathbf{A}^\top \mathbf{y}.
\]

When
\[
\mathbf{G}=\frac{1}{K}\mathbf{A}^\top \mathbf{A} \approx \mathbf{I},
\]
we have
\[
\mathbf{A}^\top \mathbf{A} \approx K \mathbf{I}, \qquad (\mathbf{A}^\top \mathbf{A})^{-1}\approx \frac{1}{K}\mathbf{I}.
\]

Therefore, the inverse problem does not strongly amplify particular spatial directions, and the backprojected estimate
\[
\frac{1}{K}\mathbf{A}^\top \mathbf{y} = \mathbf{Go} + \frac{1}{K}\mathbf{A}^\top\boldsymbol{\eta}
\]
provides an approximately unbiased estimate of the object up to measurement noise.

Second, the measurement operator approximately preserves distances in the object space. For two objects $\mathbf{o}_1$ and $\mathbf{o}_2$, let $\mathbf{h}=\mathbf{o}_1-\mathbf{o}_2$. Then
\[
\frac{1}{K}\|\mathbf{Ah}\|_2^2 = \mathbf{h}^\top \mathbf{Gh}.
\]

If $\mathbf{G}\approx \mathbf{I}$, then
\[
\frac{1}{K}\|\mathbf{Ah}\|_2^2  \approx\|\mathbf{h}\|_2^2.
\]

Thus, two distinct objects remain distinguishable after SPI measurement. In this sense, a sampling matrix with $\mathbf G\approx \mathbf I$ preserves image information isotropically and reduces cross-talk between spatial locations.

We next examine the entrywise statistics of the Gram matrix for random binary patterns and its exact form for a complete Hadamard basis. First, we consider random binary SPI patterns with
\[
m_{ki}\in\{-1,+1\}, \qquad \mathbb{P}(m_{ki}=+1)=\mathbb{P}(m_{ki}=-1)=\frac12,
\]
where the entries are independently sampled from a Rademacher distribution~\citesupp{hitczenko1994rademacher}. The diagonal entries of $\mathbf G$ are exactly one:
\[
G_{ii} = \frac{1}{K}\sum_{k=1}^{K}(m_{ki})^2 = 1.
\] For $i\neq j$, the off-diagonal entries are
\[
G_{ij} = \frac{1}{K}\sum_{k=1}^{K}m_{ki} m_{kj}.
\]

Since $m_{ki}$ and $m_{kj}$ are independent zero-mean Rademacher variables, the product $m_{ki} m_{kj}$ is also a zero-mean Rademacher variable. Therefore,
\[
\mathbb{E}[G_{ij}]=0, \qquad \mathrm{Var}(G_{ij})=\frac{1}{K}.
\]

Thus, \(\mathbb{E}[G] = \mathbf I\). For each fixed pair of distinct spatial locations, the normalized inner product between the corresponding sensing columns has zero mean and \(1/K\) variance.

Hadamard modulation provides a deterministic counterpart. Let $\mathbf H\in\{-1,+1\}^{N\times N}$ denote a Hadamard matrix satisfying
\[
\mathbf H^\top \mathbf H = N \mathbf I.
\]

If all $N$ Hadamard patterns are used, i.e., $A=\mathbf H$ and $K=N$, then

\[
\mathbf G = \frac{1}{K}\mathbf A^\top \mathbf A = \frac{1}{N}\mathbf H^\top \mathbf H = \mathbf I.
\]

Thus, full Hadamard sampling gives an exactly orthogonal sampling matrix on the native reconstruction grid. The Hadamard case therefore provides a well-defined static reference for the analysis in the following section, where we examine how scene motion changes the effective sampling process and introduces additional sub-pixel sampling diversity. By contrast, for independent random binary patterns, the identity \(G = I\) holds only in expectation; the off-diagonal fluctuations of \(G\) decrease as \(K^{-1/2}\), so that \(G\) approaches \(I\) as the number of patterns \(K\) increases relative to the number of pixels \(N\).

\subsection{Spatiotemporal sampling in dynamic single-pixel imaging}

\label{sec:dynamicpatterns}

\begin{figure}[t]
\centering
\includegraphics[width=\linewidth]{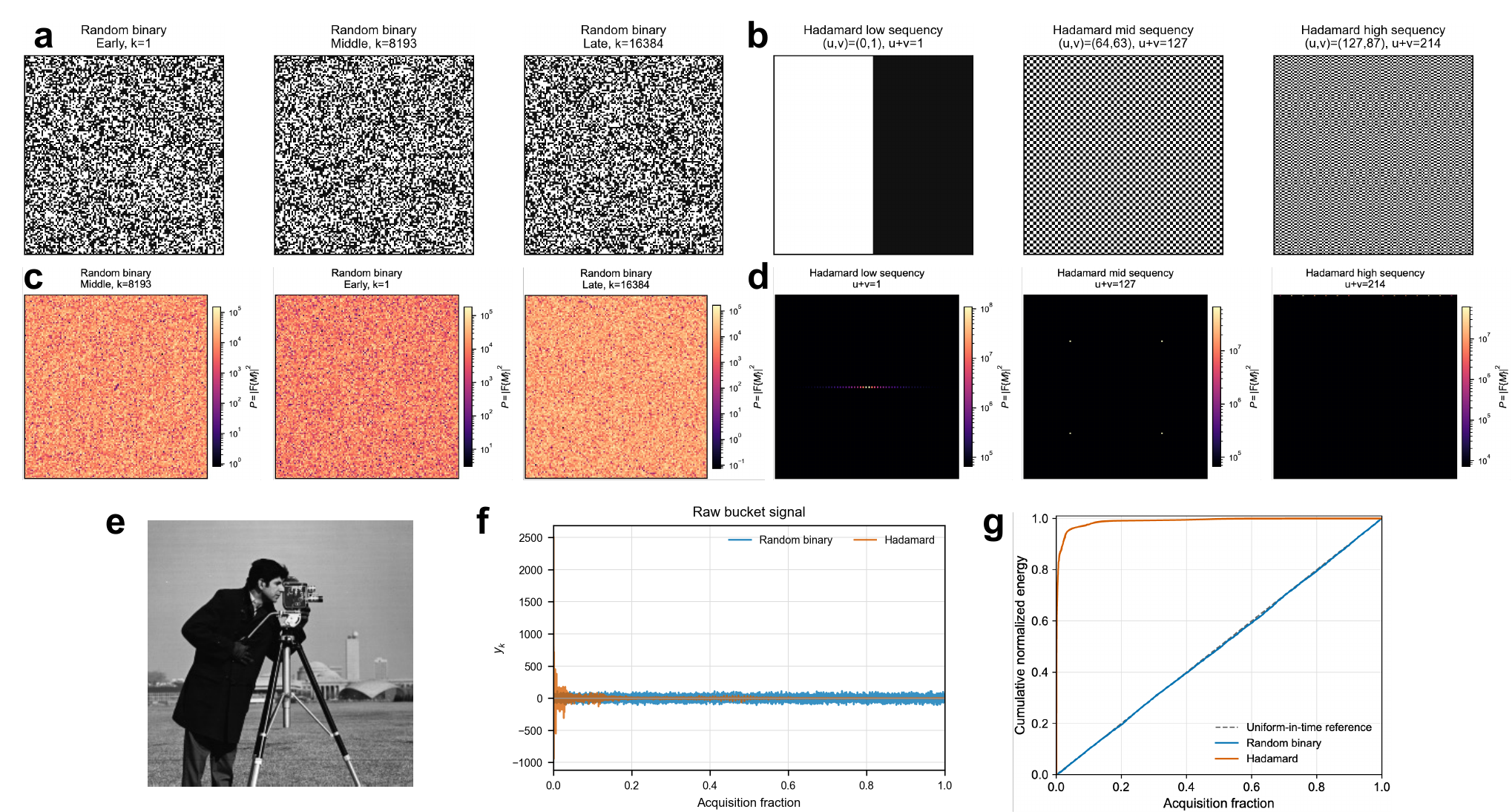}
\caption{\textbf{Spatiotemporal sampling of random binary and sequency-ordered Hadamard patterns.}
Representative random binary patterns show similar broadband structure at early, middle, and late acquisition times, whereas sequency-ordered Hadamard patterns progress from low to high spatial sequency. Fourier power spectra show that random binary patterns provide broadband spatial constraints, while Hadamard patterns follow a frequency-ordered acquisition. Bucket measurements simulated with a $128\times128$ Cameraman image further show that Hadamard measurement energy is concentrated at early acquisition times, whereas random binary sampling is closer to a uniform-in-time energy distribution.}
\label{fig:supp_pattern_sampling_cameraman}
\end{figure}

We now consider the dynamic setting, where the order and timing of these patterns also become important. Because the scene changes during acquisition, the sampling strategy determines how spatial information is distributed over time and, in turn, affects the stability of spatiotemporal reconstruction. In dynamic single-pixel imaging, each predicted measurement can be written as
\[
y_k =
\left\langle
M_k(\mathbf{x}),
B_{\theta_B}
\left(
T_{\theta_T}(t_k)
\begin{bmatrix}
x\\y\\1
\end{bmatrix}
\right)
\right\rangle
+
\eta_k .
\]
where $M_k$ is the projected pattern at time $t_k$, $B_{\theta_B}$ is the canonical scene representation, $T_{\theta_T}(t_k)$ is the time-dependent pose transformation, and \(\eta_k\) is the measurement noise. The optimization gradient is therefore determined jointly by the spatial pattern, object structure, and motion state at the corresponding time. A favorable dynamic sampling strategy should provide spatial constraints that are well distributed over both frequency and time.

\subsubsection{Pattern-based spatiotemporal sampling}
\label{subsubsec:Pattern-based}
Supplementary Fig.~\ref{fig:supp_pattern_sampling_cameraman} compares random binary patterns and sequency-ordered Hadamard patterns from this perspective in a practical and dynamic setting. Importantly, both pattern families can perform well for the static SPI setting, but they differ in how spatial-frequency information is distributed over acquisition time.

For differential random binary measurements, the effective pattern can be treated as a mean-free random vector with entries in $\{-1,+1\}$. Let $\mathbf{m}_k \in \{-1, +1\}^{N}$ denote the vectorized $k$-th random pattern.  As shown in Section \ref{sec:secondorder}, independent Rademacher patterns satisfy \(\mathbb{E}[G]=\mathbf I\) for any \(K\), and each off-diagonal entry has variance \(1/K\).

Because the patterns are not ordered by spatial frequency, low- and high-frequency constraints are interleaved throughout the acquisition process. For the example in Supplementary Fig.~\ref{fig:supp_pattern_sampling_cameraman}, random binary patterns distribute measurement energy more evenly across acquisition time. This temporal distribution may help joint scene-motion optimization.

In contrast, sequency-ordered Hadamard sampling has a distinct spatiotemporal organization. For a static object and a complete Hadamard basis, the sensing matrix satisfies
\[
\mathbf{H}^{\top}\mathbf{H}=N\mathbf{I},
\]
so the ordering of the Hadamard patterns does not affect the conditioning of the static inverse problem on the native reconstruction grid. Under object motion, however, each pattern is paired with a different pose $T(t_k)$. Sequency ordering therefore introduces a deterministic coupling between acquisition time and spatial scale: low-sequency patterns are measured early, whereas high-sequency patterns are measured later.

For the Cameraman example in Supplementary Fig.~\ref{fig:supp_pattern_sampling_cameraman}, the cumulative sum of squared bucket measurements rises rapidly during the early part of the sequency-ordered Hadamard sequence, whereas it grows more uniformly over the random binary sequence. This energy distribution depends on the target image and does not necessarily imply weaker constraints on fine details. In a moving scene, a more relevant distinction is the coupling between acquisition time and pattern spatial scale. High-sequency patterns are acquired later in the Hadamard sequence and contain more closely spaced sign transitions along one or both spatial axes. Consequently, these patterns can be more sensitive to residual pose errors, as small positional deviations may cause substantial changes in object-pattern alignment. For example, a small error in the estimated position of a bright feature near a pattern boundary may place it on the opposite side of that boundary, reversing the sign of its predicted contribution to the bucket measurement. Such pose-induced inconsistencies can therefore degrade the recovery of fine spatial details.

\subsubsection{Extension to scanning-based imaging}
\label{subsubsec:scanning-based}

The spatiotemporal sampling effect discussed above also applies to a broader class of single-pixel-based imaging systems that acquire spatial information sequentially. Examples include laser scanning microscopy, such as confocal and multiphoton microscopy, as well as scanning-based photoacoustic microscopy~\citesupp{denk1990two,wang2014photoacoustic}. In these systems, each measurement samples a localized region around the current scan position. As the scan progresses across the field of view, different spatial locations are measured at different times, directly coupling spatial sampling to scene dynamics.

In this scan-mode setting, each localized measurement can be approximated by a localized ('delta'-like) sampling pattern,
\[
M_k(\mathbf{x})=\delta(\mathbf{x}-\mathbf{x}_k),
\]
where \(M_k(\mathbf{x})\) denotes the spatial sampling pattern for the \(k\)-th measurement, \(\mathbf{x}\) denotes spatial position, $\mathbf{x}_k$ is the sampled location. With scan-mode acquisition, each measurement captures information from only a small region of the field of view. This gives less spatial information at each time point and makes it harder to recover the scene and its motion together.

For a delta sampling pattern, the Fourier magnitude is independent of the sampled location, while the phase depends on $\mathbf{x}_k$:
\[
\mathcal{F}{\delta(\mathbf{x}-\mathbf{x}_k)}
=
\exp[-i2\pi \mathbf{f}^{\top}\mathbf{x}_k].
\]
where \(\mathbf{f}\) the spatial-frequency coordinate, and \(\mathcal{F}\{\cdot\}\) the Fourier transform.

\begin{figure}[t]
\centering
\includegraphics[width=\linewidth]{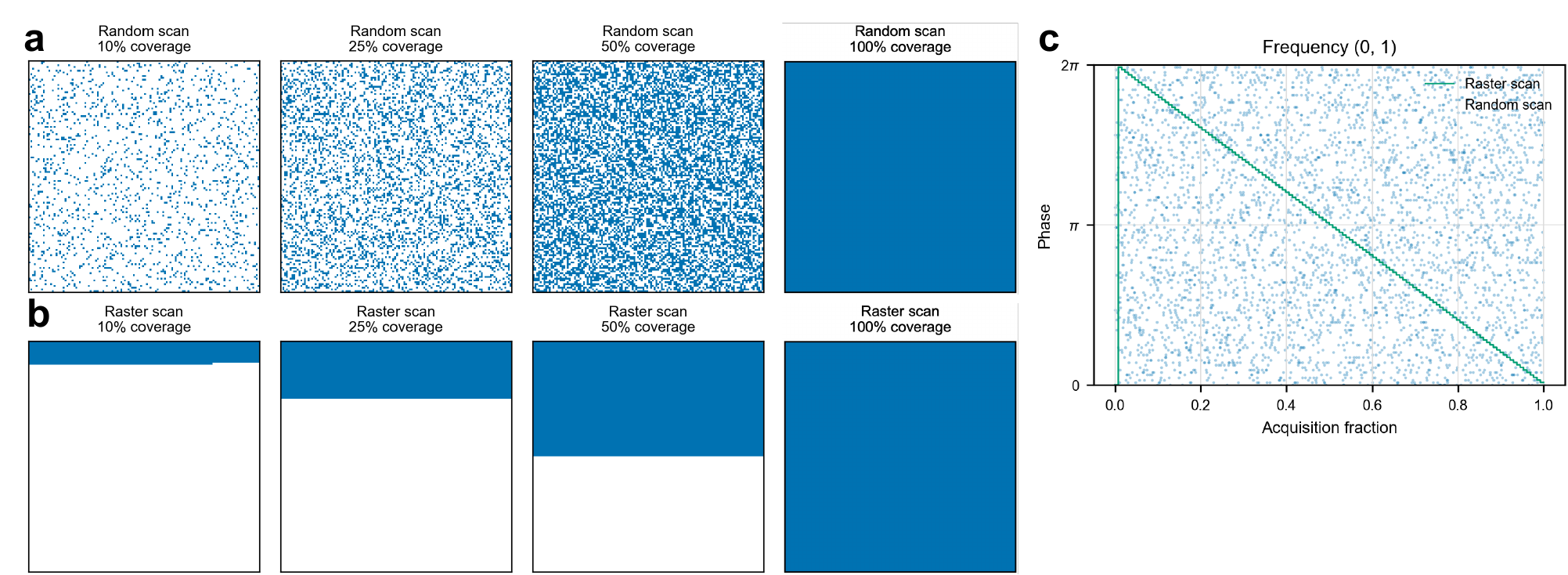}
\caption{\textbf{Spatiotemporal sampling of random and sequential scan modes.}
\textbf{(a)} Random point scanning distributes sampled locations across the field of view throughout acquisition, whereas \textbf{(b)} sequential raster point scanning covers the field in an ordered spatial trajectory. Because scan patterns are localized delta measurements, their Fourier magnitude is identical and the sampled position is encoded in the Fourier phase. \textbf{(c)} Phase evolution at a representative spatial frequency shows that raster point scanning produces a deterministic phase trajectory, whereas random point scanning produces irregular phase evolution and breaks spatial-time coupling.}
\label{fig:supp_scan_sampling}
\end{figure}

Random point scanning and raster point scanning are two common strategies in laser scanning imaging. They use the same set of localized delta sampling patterns and therefore have the same Fourier magnitude distribution. The main difference is the order in which spatial locations are visited, which changes the phase evolution and the coupling between spatial sampling and acquisition time. Supplementary Fig.~\ref{fig:supp_scan_sampling} shows that random point scanning rapidly distributes samples across the field of view and produces irregular phase evolution over acquisition time. In contrast, sequential raster point scanning covers the field in an ordered manner and produces a deterministic phase trajectory. Under object motion, this strong coupling between spatial location and acquisition time can introduce directional bias and motion-dependent distortion.

Oversampled random point scanning helps compensate for the lack of spatial multiplexing by repeatedly constraining different regions of the scene under different motion states. If scan locations are sampled uniformly at random, the expected sampling operator satisfies
\[
\mathbb{E}
\left[
\sum_{k=1}^{K}
\mathbf{e}_{i_k}\mathbf{e}_{i_k}^{\top}
\right]
=
\frac{K}{N}\mathbf{I}.
\]
where $N$ is the number of native pixels, $K$ is the number of scan measurements, and $\mathbf{e}_{i_k}$ is the one-hot vector corresponding to the sampled location. When $K>N$, repeated random sampling provides redundant constraints over the field of view and stabilizes the optimization direction. 

Therefore, although scan mode is less informative per measurement than pattern projection, random oversampled scanning can still support NeuSPI reconstruction and motion estimation.

Taken together, the pattern-based and scanning-based analyses show that dynamic imaging performance depends not only on what spatial information is measured, but also on when it is measured. Sampling strategies that distribute spatial information more broadly over time can reduce deterministic coupling between scene motion and acquisition, leading to more stable spatiotemporal reconstruction. Specifically, random binary pattern projection provides temporally distributed broadband constraints and is favorable for joint texture-motion optimization. Sequency-ordered Hadamard sampling remains efficient for recovering coarse structure but can be more sensitive to motion-induced high-frequency mismatch. Random point scanning mode provides weaker local constraints, but oversampling and randomized spatial order reduce deterministic spatial-time coupling and improve optimization stability.

\subsection{Comparison of different sampling strategies for dynamic NeuSPI imaging}
\label{sec:supp_sampling_comparison}

\begin{figure}[t]
\centering
\includegraphics[width=0.7\linewidth]{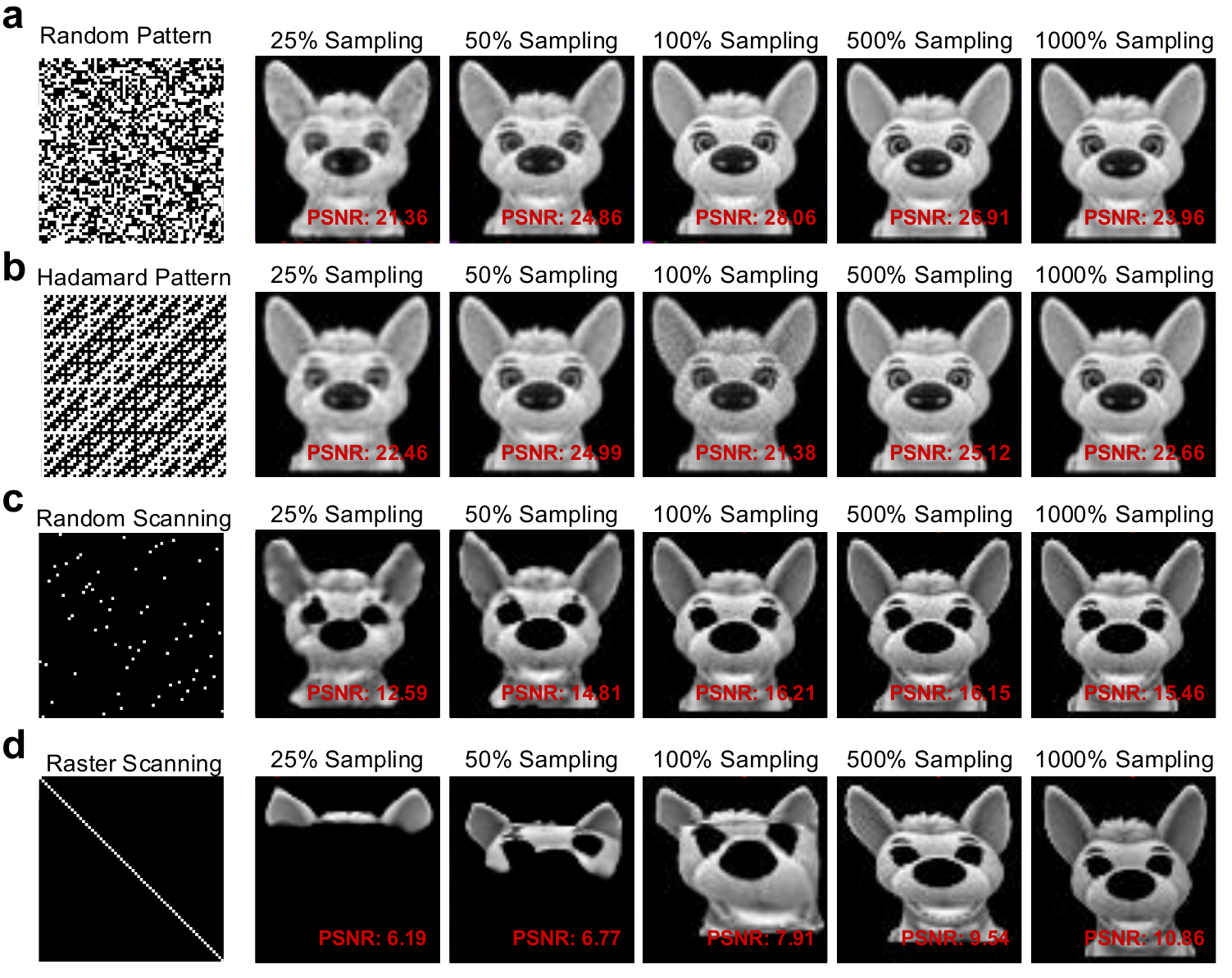}
\caption{\textbf{Dynamic NeuSPI reconstruction under different acquisition strategies and sampling ratios.}
From top to bottom: \textbf{(a)} random binary pattern projection, \textbf{(b)} sequency-ordered Hadamard pattern projection, \textbf{(c)} random point scanning, and \textbf{(d)} raster point scanning. From left to right: representative modulation pattern and reconstruction results at sampling ratios of 25\%, 50\%, 100\%, 500\%, and 1,000\%. For quantitative evaluation, we independently min-max normalized first ground-truth and reconstructed frame. Then, PSNR was computed at epoch 10,000 by comparing the two corresponding frames. Random binary patterns consistently provide the best reconstruction quality across all full-sampling and oversampling regimes. Although sequency-ordered Hadamard patterns perform slightly better under severe undersampling by preferentially capturing low-spatial-frequency information, random binary patterns outperform them once the acquisition becomes fully sampled. Random point scanning also consistently outperforms raster point scanning by reducing deterministic coupling between spatial location and acquisition time. 
}
\label{fig:supp_pattern_sampling}
\end{figure}

The analyses in Sections \ref{sec:secondorder} and \ref{sec:dynamicpatterns} suggest that successful dynamic NeuSPI reconstruction depends not only on the number of acquired measurements but also on how spatial information is distributed throughout the acquisition sequence. To validate these observations in simulation, we compare four representative acquisition strategies: random binary pattern projection, sequency-ordered Hadamard pattern projection, random point scanning, and sequential raster point scanning.

To compare different acquisition strategies on a common scale, we normalize the number of acquired measurements by the number of modulation pixels in the native modulation grid, which defines the nominal spatial sampling resolution of single-pixel and related single-pixel-based imaging systems. We define the sampling ratio as the number of acquired single-pixel measurements normalized by the number of native-grid scene pixels as
\[
R_{\mathrm{meas}}=\frac{K}{HW}.
\]
where $K$ denotes the number of acquired measurements and $H\times W$ denote the two-dimensional spatial resolution of the modulation pattern, and \(H\) and \(W\) are the numbers of modulation pixels along the vertical and horizontal directions, respectively. Thus, \(R_{\mathrm{meas}}\) gives the number of measurements per native modulation pixel.

In Supplementary Fig.~\ref{fig:supp_pattern_sampling}, the sampling ratios of this dynamic scenario vary from 25\%, 50\%, 100\%, 500\%, and 1000\% to span from undersampling to increasingly strong oversampling conditions. We use this ratio as a way to compare acquisition density across different sampling strategies. We simulated rigid planar motion on a \(64 \times 64\) grid spanning a \(10 \times 10 \mathrm{mm}^2\) field of view. The motion combined two-dimensional translation with in-plane rotation about the image center. We generated the trajectory by integrating independently sampled random accelerations with velocity damping and a fixed random seed. All four strategies followed the same trajectory for a given measurement count, and shorter acquisitions used the initial portion of that trajectory. Across the five acquisition lengths at the five sampling ratios, the mean translational speed ranged from 16.71 to 18.58 mm/s, and the peak speed was 55.78 mm/s. During the longest acquisition (40,960 measurements over 1.862 s at the sampling ratio of 1,000\%), the scene center was, on average, 8.71 pixels from its initial position. Its maximum displacement reached 15.81 pixels, or 24.7\% of the image width. Over the same interval, the orientation varied by up to \(4.43^\circ\) from its initial value. 

Supplementary Fig.~\ref{fig:supp_pattern_sampling}(a,b) compares random binary and sequency-ordered Hadamard pattern projection. At sampling ratios of 25\% and 50\%, Hadamard patterns yielded higher PSNR than random binary patterns. This result is consistent with the early acquisition of low-sequency patterns, which capture coarse structure in the target. At 100\%, 500\%, and 1,000\%, random binary patterns yielded the highest PSNR among all four strategies. Their PSNR peaked at 28.06~dB at 100\% and decreased to 26.91 and 23.96~dB at 500\% and 1{,}000\%, respectively. In the oversampled Hadamard acquisitions, the ordered basis was repeated, so high-sequency patterns occurred late in each cycle.

In Supplementary Fig.~\ref{fig:supp_pattern_sampling}(c-d), we further evaluate NeuSPI under scanning-based acquisition: random point scanning and raster point scanning. Although each scan measurement probes only a localized spatial position and therefore provides less spatial information than a multiplexed pattern measurement, NeuSPI can still recover the dynamic scene when sufficient sampling diversity is provided. Because each scan measurement probes only a localized spatial position, scanning provides less spatial information per measurement than multiplexed pattern projection. As a result, scanning-based reconstruction generally requires greater sampling redundancy. Even so, NeuSPI can still recover the dynamic scene when sufficient spatial and temporal sampling diversity is provided. Among the two scanning strategies, random point scanning consistently outperforms raster point scanning across the evaluated sampling ratios. Random point scanning distributes sampled positions throughout the field of view and across acquisition time, providing more diverse motion-dependent constraints and reducing deterministic coupling between spatial position and time. This makes it better suited to the joint scene--motion optimization in NeuSPI. In contrast, raster point scanning repeatedly samples neighboring positions at neighboring times, making the measurements more sensitive to motion-induced distortion and directional artifacts.

Overall, these results agree well with the theoretical analyses presented in Sections \ref{subsubsec:Pattern-based} and \ref{subsubsec:scanning-based}. They demonstrate that reconstruction performance is highly dependent on how spatial information is distributed over time. Among the evaluated acquisition strategies, random binary pattern projection provides the most favorable balance between spatial multiplexing and spatiotemporal diversity, resulting in the most robust dynamic SPI reconstruction.

\section{Motion-induced sub-pixel sampling diversity and distinguishability}
\label{sec:supp_subpixel}

In this section, we develop a theoretical analysis of how relative motion can make sub-pixel spatial locations distinguishable in single-pixel measurements and introduce additional sampling diversity beyond the native modulation grid. The second-order analysis for static SPI setting in section~\ref{sec:secondorder} provides a useful baseline. But in dynamic SPI, the effective sensing vector is determined by both the projected pattern and the relative displacement and rotation between the object and the modulation grid at each measurement time. To make
this explicit, let $\mathbf{o}_{\mathrm{HR}}\in\mathbb{R}^{N_{\mathrm{HR}}}$ denote the vectorized canonical scene sampled on a high-resolution grid $\{\mathbf{x}_i\}_{i=1}^{N_{\mathrm{HR}}}$. For a fixed motion trajectory and the $k$-th measurement, the discretized forward model is linear in the scene intensities and can be written as
\[
y_k = \mathbf{a}_k^\top \mathbf{o}_{\mathrm{HR}}+\eta_k,
\]
where $\mathbf{a}_k\in\mathbb{R}^{N_{\mathrm{HR}}}$ is the effective sensing vector induced by both the $k$-th modulation pattern and the object pose at that time. If $\mathbf T_k$ maps the modulation-grid coordinate to the canonical scene coordinate, then for a rigid or affine transformation the effective sampling weight at a canonical coordinate $\mathbf{x}_i$ can be written as
\[
a_{ki}
=
M_k\!\left(\mathbf T_k^{-1}\mathbf{x}_i\right),
\]
up to a constant Jacobian factor, where \(M_k \in \{-1, +1\}\) denotes the signed pattern. Thus, the effective pattern seen by the canonical scene is the projected modulation pattern warped by the inverse motion. Stacking all measurements gives
\[
\mathbf{y}
=
\mathbf{A}_{\mathrm{eff}}\mathbf{o}_{\mathrm{HR}}+\boldsymbol{\eta},
\qquad
\mathbf{A}_{\mathrm{eff}}
=
\begin{bmatrix}
\mathbf{a}_1^\top\\
\mathbf{a}_2^\top\\
\vdots\\
\mathbf{a}_K^\top
\end{bmatrix}.
\]
The relevant second-order sampling matrix for sub-pixel reconstruction is therefore
\[
\mathbf G_{\mathrm{eff}}
=
\frac{1}{K}\mathbf{A}_{\mathrm{eff}}^\top \mathbf{A}_{\mathrm{eff}},
\qquad
(G_{\mathrm{eff}})_{ij}
=
\frac{1}{K}\sum_{k=1}^{K}a_{ki}a_{kj}.
\]
The off-diagonal entry $(G_{\mathrm{eff}})_{ij}$ measures how similarly two high-resolution spatial locations $\mathbf{x}_i$ and $\mathbf{x}_j$ are encoded by the dynamic measurement sequence. Large off-diagonal values indicate cross-talk: changing the intensity at $\mathbf{x}_i$ and changing the intensity at $\mathbf{x}_j$ produce similar bucket-signal variations and are therefore difficult to distinguish.

This distinction is particularly important when the reconstruction grid is finer than the native modulation grid. Suppose the modulation pattern is piecewise constant over native pattern cells. Let $c(\mathbf{x})$ denote the native modulation cell containing coordinate $\mathbf{x}$. Without motion, $\mathbf{T}_k=\mathbf{I}$ for all $k$, and therefore
\[
a_{ki}=M_k(\mathbf{x}_i).
\]
If two high-resolution samples $\mathbf{x}_i$ and $\mathbf{x}_j$ lie within the same native modulation cell, then
\[
c(\mathbf{x}_i)=c(\mathbf{x}_j)
\quad\Rightarrow\quad
a_{ki}=a_{kj}
\quad \forall k.
\]
Consequently, their normalized correlation becomes
\[
(G_{\mathrm{eff}})_{ij}
=
\frac{1}{K}\sum_{k=1}^{K}a_{ki}a_{kj}
=
\frac{1}{K}\sum_{k=1}^{K}a_{ki}^{2}
= 1.
\]
Thus, without relative sub-pixel motion, high-resolution samples inside the same native modulation pixel can have identical measurement contribution profile. They are not independently constrained by the bucket measurements, which limits the recoverability of sub-pixel structures.

Sub-pixel motion changes this situation by shifting the relative phase between the canonical scene and the modulation grid. With motion, the effective weights become
\[
a_{ki} = M_k\!\left(\mathbf{T}_k^{-1}\mathbf{x}_i\right), \qquad a_{kj} = M_k\!\left(\mathbf{T}_k^{-1}\mathbf{x}_j\right).
\]
Even if $\mathbf{x}_i$ and $\mathbf{x}_j$ are located within the same native cell in the reference frame, the inverse-warped coordinates $T_k^{-1}\mathbf{x}_i$ and $T_k^{-1}\mathbf{x}_j$ can fall into different native cells for some measurement times. For this calculation, we assume that both inverse-warped locations lie within the active modulation area for every measurement \(k\). For random Rademacher modulation, conditioned on the motion state $T_k$, we have
\[
\mathbb{E}_{M}
\left[
a_{ki}a_{kj}\mid T_k
\right] =
\begin{cases}
1, & c(\mathbf{T}_k^{-1}\mathbf{x}_i)=c(\mathbf{T}_k^{-1}\mathbf{x}_j),\\
0, & c(\mathbf{T}_k^{-1}\mathbf{x}_i)\neq c(\mathbf{T}_k^{-1}\mathbf{x}_j).
\end{cases}
\]
Therefore,
\[
\mathbb{E}_{M}
\left[
(G_{\mathrm{eff}})_{ij}
\right]
=
\frac{1}{K}\sum_{k=1}^{K}
\mathbf{1}
\left[
c(\mathbf{T}_k^{-1}\mathbf{x}_i)=c(\mathbf{T}_k^{-1}\mathbf{x}_j)
\right].
\]
This expression shows that the off-diagonal correlation between two high-resolution locations is governed by how often they are projected onto the same native modulation cell over the motion trajectory. Without motion, this indicator can remain one for nearby sub-pixel samples. When sub-pixel motion places the two locations in different native cells during some measurements, the expected correlation between their sensing columns decreases.

For a given motion trajectory, two locations that lie within the same native modulation cell in the reference frame can receive different pattern weights during acquisition. The bucket measurements can therefore become sensitive to intensity differences between these locations. This mechanism provides additional spatial information for reconstruction on a finer grid. Figure 4 of the main text evaluates the detail recovered from this information using the estimated trajectory.

\section{Motion complexity and NeuSPI reconstruction robustness}
\label{sec:motion_ablation}
\begin{figure}[htbp]
\centering
\includegraphics[width=1.0\linewidth]{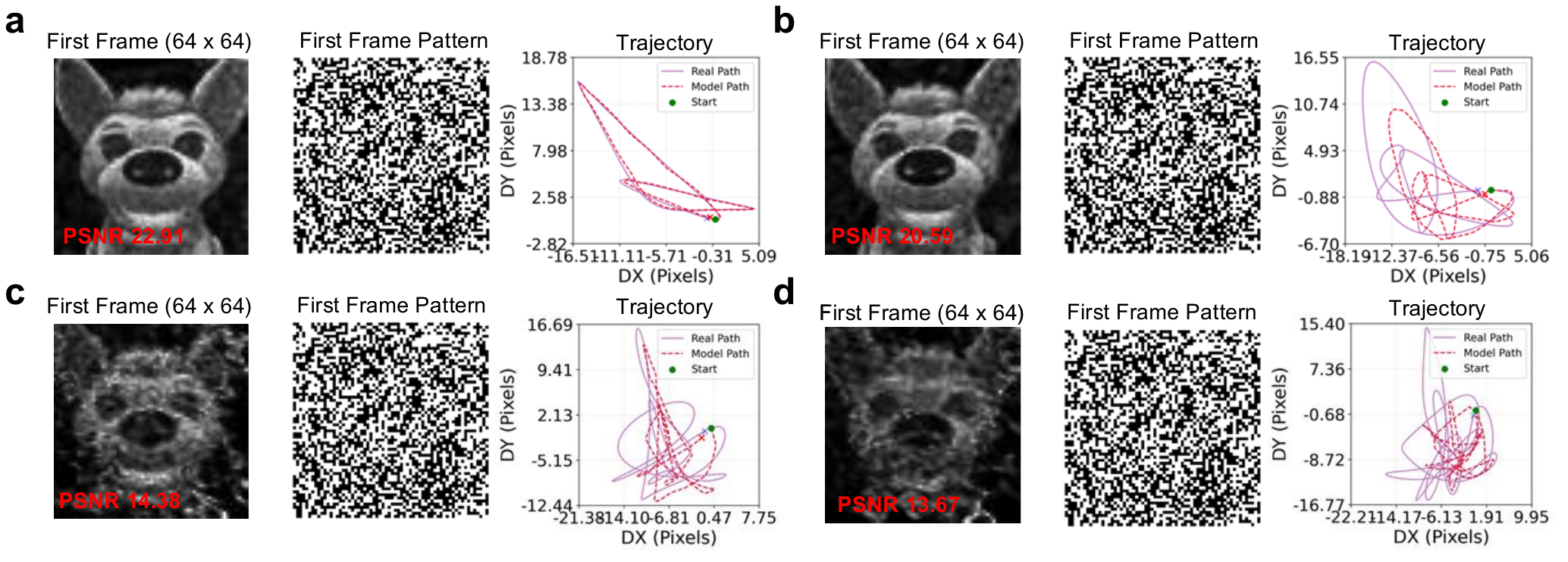}
\caption{\textbf{Effect of motion frequency on trajectory estimation and SPI reconstruction quality.}
All experiments were conducted using the same $64\times64$ target and the same sequence of random binary SPI patterns.
\textbf{(a)} Low-frequency trajectory with nominal center frequency of 10 Hz.
\textbf{(b)} Moderate-frequency trajectory with nominal center frequency of 20 Hz.
\textbf{(c)} High-frequency trajectory with nominal center frequency of 30 Hz.
\textbf{(d)} Very high-frequency trajectory with nominal center frequency of 40 Hz.
PSNR was computed at epoch 10,000 between the min-max-normalized first reconstructed frame and a TVAL3 reconstruction of the static target. Estimated and reference translations are shown in pixels relative to their respective initial positions.
}
\label{fig:supp_motion_frequency}
\end{figure}

NeuSPI decomposes the SPI reconstruction problem into two components: a motion estimation module and a scene reconstruction module. The motion module estimates the underlying object trajectory from bucket measurements, while the scene representation reconstructs the canonical object conditioned on the estimated motion. Because the reconstructed scene is generated using the predicted trajectory, errors in motion estimation can directly propagate into the reconstruction process. Understanding how trajectory complexity affects both motion estimation accuracy and reconstruction fidelity is therefore important for characterizing the limitations of the proposed framework.

To investigate this relationship, we performed a controlled simulation study using motion trajectories with different temporal frequencies. We generated random in-plane translation and rotation trajectories on a 22 kHz time grid by filtering noise in the frequency domain. For both translation and rotation, the Gaussian weighting applied to the power spectrum had a nominal center frequency \(f_c\) and a standard deviation of \(0.4f_c\). For Supplementary Fig.~\ref{fig:supp_motion_frequency}a–d, \(f_c\) was set to 10, 20, 30, and 40 Hz, respectively. Peak absolute translation along each axis was fixed at 16 pixels, and peak absolute rotation was fixed at 5°. Across these four trajectories, the mean translational distance between consecutive measurements increased from 0.019 to 0.066 pixels. All four conditions used the same sequence of 4,096 random binary patterns on a \(64 \times 64\) grid and the same reconstruction settings.

Supplementary Fig.~\ref{fig:supp_motion_frequency} presents representative reconstruction results under four motion conditions with progressively increasing temporal frequency. Supplementary Fig.~\ref{fig:supp_motion_frequency}a corresponds to the smoothest and lowest-frequency trajectory. In this case, NeuSPI accurately recovers the underlying motion path, and the reconstructed image exhibits high visual fidelity with a PSNR of 22.91 dB. In Supplementary Fig.~\ref{fig:supp_motion_frequency}b, the motion trajectory contains moderately increased temporal frequency. Although the trajectory estimation remains largely accurate, small deviations begin to appear. The reconstructed image remains recognizable but exhibits increased noise, resulting in a little bit lower reconstruction quality. Supplementary Fig.~\ref{fig:supp_motion_frequency}c shows a higher-frequency motion trajectory. Compared with panel b, the reconstructed image exhibits more pronounced artifacts, and the first-frame PSNR drops from 20.59 to 14.38~dB. Finally, Supplementary Fig.~\ref{fig:supp_motion_frequency}d represents the highest-frequency trajectory evaluated in this figure. The motion estimation module fails to accurately recover the underlying trajectory, and the reconstruction process almost collapses. The resulting image is dominated by noise-like artifacts and contains little recognizable object structure.

NeuSPI represents the scene and motion separately and uses the estimated trajectory to align each illumination pattern with the scene in the forward model. Errors in this alignment can therefore degrade the recovery of spatial detail.

\section{Ablation studies of NeuSPI representation and optimization}
\label{sec:supp_ablation}

\subsection{Effect of Scene Positional-Encoding Bandwidth on Reconstruction}
\label{sec:supp_scene_pe}
The scene representation in NeuSPI must capture both smooth image structure and fine spatial details, making the choice of positional-encoding bandwidth important for reconstruction. Fourier feature mappings can reduce the spectral bias of conventional multilayer perceptrons and improve their ability to represent higher-frequency functions~\citesupp{supp:tancik2020fourier}.
Motivated by this idea, we investigate how the frequency range of our deterministic sinusoidal positional encoding influences image reconstruction quality and the recovery of fine spatial features.

\begin{figure}[htbp]
\centering
\includegraphics[width=0.8\linewidth]{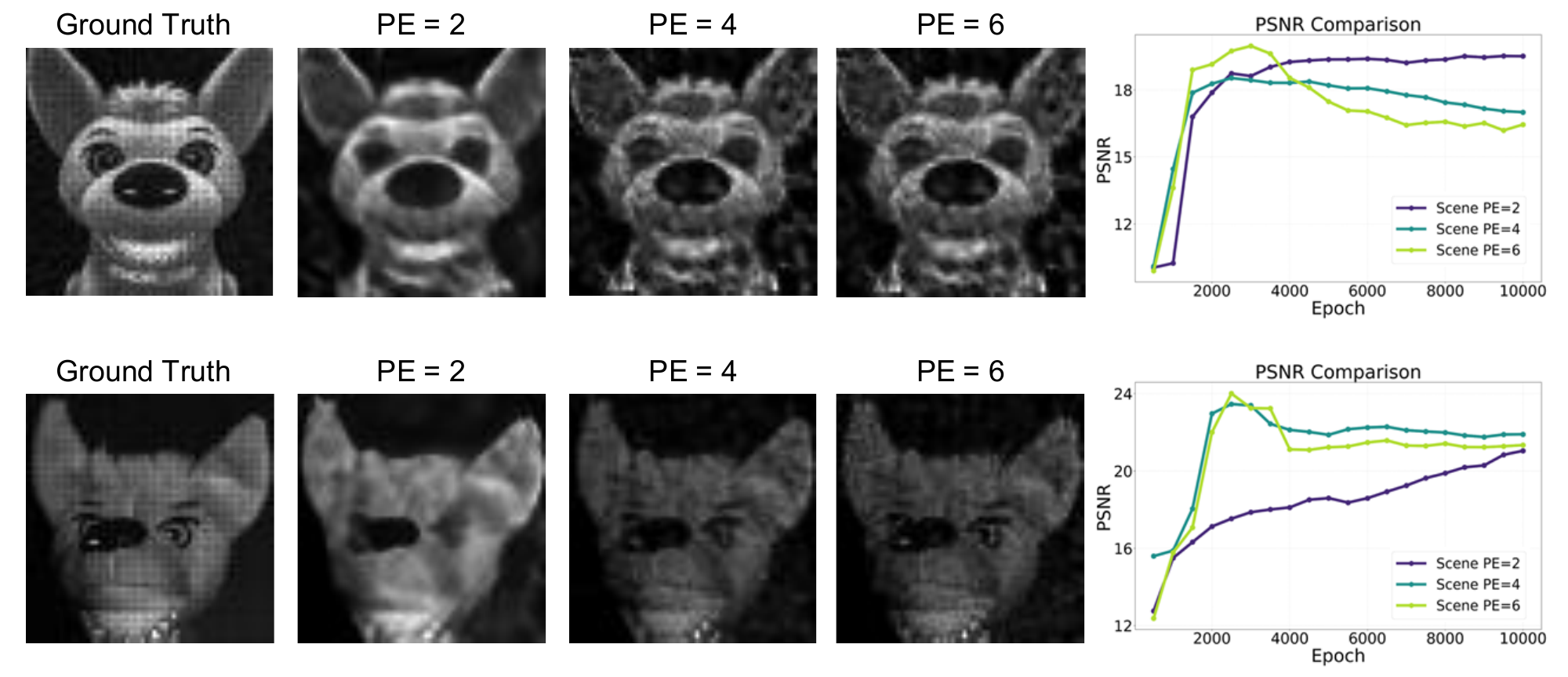}
\caption{\textbf{Effect of the positional encoding (PE) frequency on scene reconstruction.}
From left to right, the object PE frequency level increases from 2 to 6, corresponding to progressively higher-frequency sinusoidal positional encodings.
The right column shows first frame PSNR at each saved training checkpoint. The reconstructed and reference images were independently min–max normalized before comparison. The reference was a TVAL3 reconstruction of the static dog target for the top row and a static reference reconstruction of the doll for the bottom row.
Lower object PE frequency levels produce smoother but blurrier reconstructions due to limited high-frequency representation, whereas higher object PE frequency levels recover finer structures at the expense of increased high-frequency artifacts in some scenes.}
\label{fig:scene_pe}
\end{figure}

Throughout this ablation study, we keep the NeuSPI object network, motion network, and optimization settings fixed, and vary only the positional-encoding (PE) frequency level used by the object network. Within each scene, the trajectory was held fixed across PE levels, with a nominal center frequency of 40 Hz for the dog scene and 15 Hz for the doll scene. Specifically, both of the object and motion network consist of six layers, providing sufficient capacity to represent the object structure and time-varying motion while keeping the model architecture fixed across all experiments. The motion positional-encoding level is fixed at three to represent smooth temporal variation without introducing unnecessarily high-frequency motion components. The annealing rate is fixed at 0.4 to maintain the same coarse-to-fine optimization schedule across all comparisons. With these settings held constant, we vary only the positional-encoding frequency level of the object network from 2 to 6, allowing us to isolate how spatial encoding bandwidth affects reconstruction quality.

Supplementary Fig.~\ref{fig:scene_pe} presents representative reconstruction results together with the corresponding PSNR curves for two different target scenes. For the first scene (top row in Supplementary  Fig.~\ref{fig:scene_pe}), using a low object PE frequency level (PE = 2) produces a blurred reconstruction. Increasing the object PE frequency level enables the network to recover progressively finer structures, demonstrating that higher-frequency positional encodings improve the representation of high-frequency image details. However, higher object PE frequency levels also introduce visible high-frequency artifacts and jitter-like noise, particularly around object boundaries. Interestingly, although the visual sharpness improves, the corresponding PSNR does not necessarily increase. Since PSNR is a pixel-wise MSE-based metric, smoother reconstructions that preserve the overall object structure can achieve comparable or even higher numerical scores despite appearing perceptually blurrier. For the second scene (bottom row in Supplementary  Fig.~\ref{fig:scene_pe}), a similar tendency is observed. A low object PE frequency level again produces an overly smooth reconstruction with substantial loss of fine structures. Increasing the object PE frequency level significantly improves structural fidelity while introducing fewer high-frequency artifacts than observed in the first example. For this scene, PE = 6 reached the highest PSNR during training, while PE = 4 yielded the highest PSNR at the final epoch.

Among the three scene PE levels tested, PE = 2 yielded the highest final-epoch PSNR for the dog scene (40 Hz), while PE = 4 yielded the highest final-epoch PSNR for the doll scene (15 Hz). Lower object PE frequency levels favor smooth reconstructions but suffer from limited high-frequency representation due to spectral bias, whereas higher object PE frequency levels enable richer detail reconstruction at the risk of introducing high-frequency artifacts. Therefore, the object PE controls the trade-off between reconstruction smoothness and fine-detail representation.

\subsection{Temporal Interpolative Optimization versus Random-Batch Optimization}
\label{sec:supp_temporal_optimization}
\begin{figure}[htbp]
\centering
\includegraphics[width=0.85\linewidth]{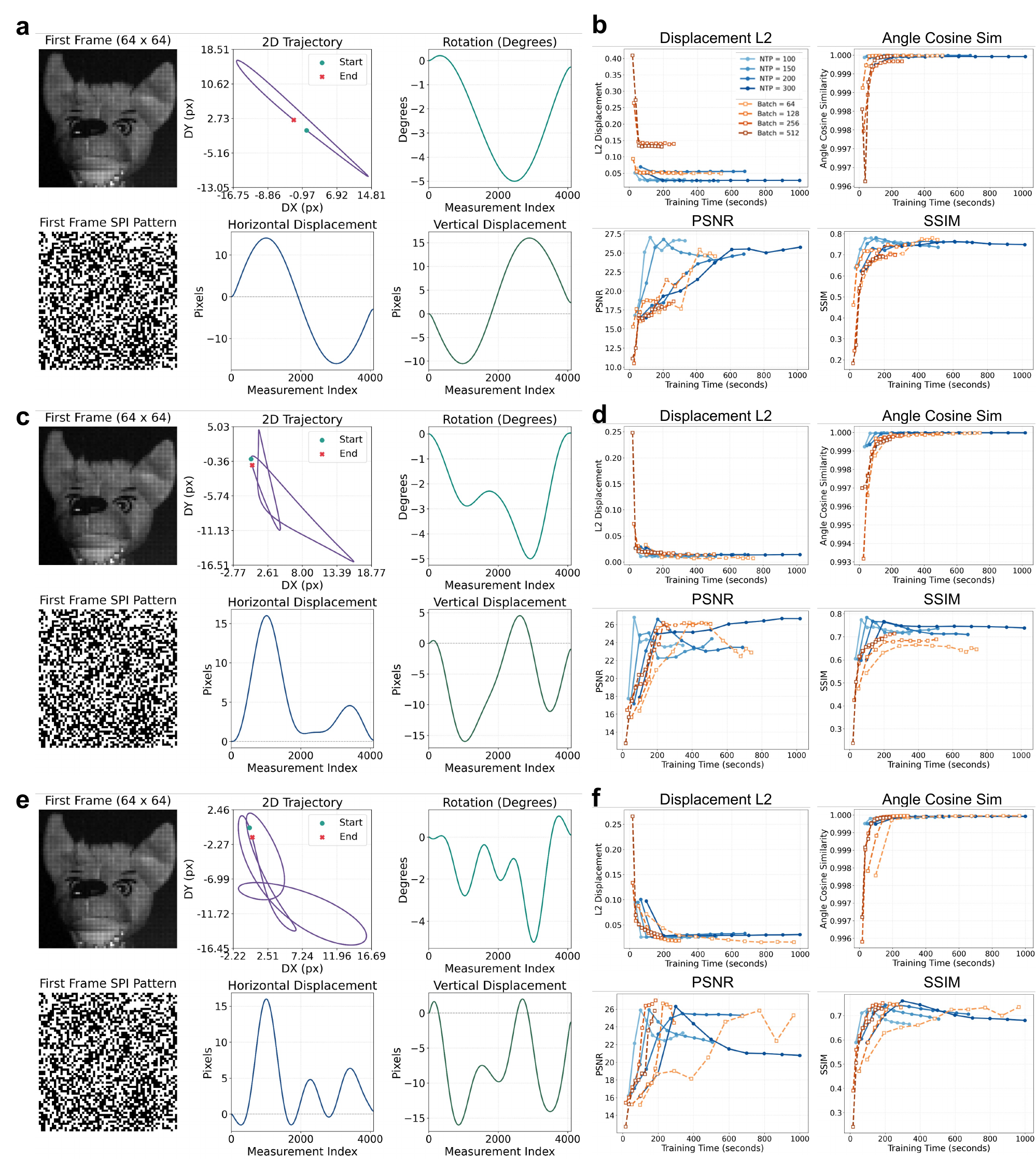}
\caption{\textbf{Comparison between temporal interpolative (TI) optimization and random batch (RB) optimization.}
\textbf{(a)} Lowest-frequency motion trajectory used in this study. The first frame, random binary SPI pattern, two-dimensional trajectory, rotational motion, and horizontal/vertical displacement profiles are shown.
\textbf{(b)} Optimization results corresponding to the trajectory in (a).
\textbf{(c)} Intermediate-frequency motion trajectory.
\textbf{(d)} Optimization results corresponding to the trajectory in (c).
\textbf{(e)} Highest-frequency motion trajectory considered in this figure.
\textbf{(f)} Optimization results corresponding to the trajectory in (e).
For TI, NTP denotes the number of temporal anchor points used for interpolation. For RB, Batch denotes the temporal batch size.
The trajectories in a, c, and e were generated as described in Section~\ref{sec:motion_ablation}, with nominal center frequencies of 5, 10, and 15 Hz, respectively. Displacement L2 is the mean Euclidean distance between the estimated and reference translations in normalized image coordinates, with each trajectory expressed relative to its initial position. PSNR and SSIM were evaluated at each saved checkpoint using the first reconstructed frame and the static reference image, each min–max normalized independently.
}
\label{fig:interp}
\end{figure}

One of the contributions of the proposed NeuSPI reconstruction framework is the temporal interpolative (TI) optimization strategy introduced in Section IV.C. 2. In SPI reconstruction, the target signal is a temporal image sequence of size $T \times H \times W$, where $T$ denotes the number of SPI measurements. In practical SPI systems, $T$ can become extremely large. For example, under a fully sampled acquisition setting, the number of measurements is equal to the number of image pixels, i.e., $T=H \times W$. Consequently, the temporal dimension grows proportionally with image resolution, resulting in computational and memory costs during optimization. To alleviate this issue, we propose a TI optimization strategy that approximates measurements using a sparse temporal grid
\[
S=\{S_1,S_2,\ldots,S_N\},
\qquad N \ll T.
\]

Instead of explicitly predicting all temporal images, the proposed formulation predicts images only at the sparse temporal anchors and reconstructs intermediate images through linear interpolation. The method assumes that both pixel values and motion trajectories between neighboring anchor frames vary approximately linearly over time, enabling intermediate frame reconstruction via linear interpolation. Under this assumption, images at intermediate timestamps can be approximated using interpolated states. 

Without the proposed TI strategy, a straightforward alternative is a random batch (RB) optimization that uses randomly sampled temporal chunks during training. This strategy reduces memory consumption by processing only a subset of temporal measurements at each iteration, introducing stochasticity in the optimization process.

In this section, we compare these two optimization strategies under varying motion frequencies. Specifically, we evaluate the influence of temporal-grid resolution in TI optimization and the temporal batch size used in RB optimization. All experiments were conducted using simulated dynamic SPI measurements generated from $64\times64$ random binary modulation patterns. TI optimization experiments were trained for 10,000 epochs, while RB optimization experiments were trained for 500 epochs. All experiments used the same network configuration, where the number of object network’s layers and motion network’s layers is 6, and the number of frequencies for positional encoding in both networks is 4. In this section and Fig.~\ref{fig:interp}, NTP indicates the number of temporal anchor points.

Supplementary Figs.~\ref{fig:interp}a,b correspond to the smoothest motion trajectory evaluated in this study. Under this condition, the local smoothness assumption is strongly satisfied. The proposed TI optimization consistently achieves faster convergence than RB optimization while simultaneously obtaining lower displacement error and improved reconstruction quality. Interestingly, increasing the temporal-grid resolution does not always improve performance. Very dense temporal grids introduce additional optimization overhead while providing limited approximation benefits, indicating the existence of a practical trade-off between interpolation accuracy and computational efficiency.

Supplementary Figs.~\ref{fig:interp}c,d show results for a motion trajectory containing moderate-frequency components. Although the performance gap between TI and RB becomes smaller, TI continues to exhibit faster convergence and generally superior reconstruction quality. The displacement error becomes increasingly competitive between the two methods, suggesting that the interpolation assumption becomes less accurate as the temporal dynamics become more complex. Nevertheless, TI maintains favorable reconstruction quality while requiring substantially fewer effective temporal evaluations.

Supplementary Figs.~\ref{fig:interp}e,f present the most challenging trajectory containing the highest motion frequency. In this regime, the assumption underlying TI becomes increasingly violated. In conclusion, the performance gap between TI and RB becomes much smaller for both motion estimation and image reconstruction. Interestingly, TI often reaches its peak reconstruction quality for PSNR earlier during optimization, indicating improved optimization efficiency.

Overall, the results reveal a clear relationship between motion frequency and the effectiveness of TI. When the underlying motion varies smoothly over time, the proposed optimization provides faster convergence, improved motion estimation, and superior reconstruction quality compared to RB. As the temporal frequency increases, the advantage gradually diminishes because the assumption in TI becomes less valid.

Nevertheless, even in challenging scenarios, TI remains highly competitive while significantly reducing the number of explicitly optimized temporal states. These findings suggest that the proposed method provides an effective trade-off between computational efficiency and reconstruction accuracy for dynamic SPI problems where motion trajectories exhibit moderate temporal smoothness.

\subsection{Reconstruction Resolution and Computational Cost}
\label{sec:supp_computational_cost}

\begin{figure}[htbp]
\centering
\includegraphics[width=1.0\linewidth]{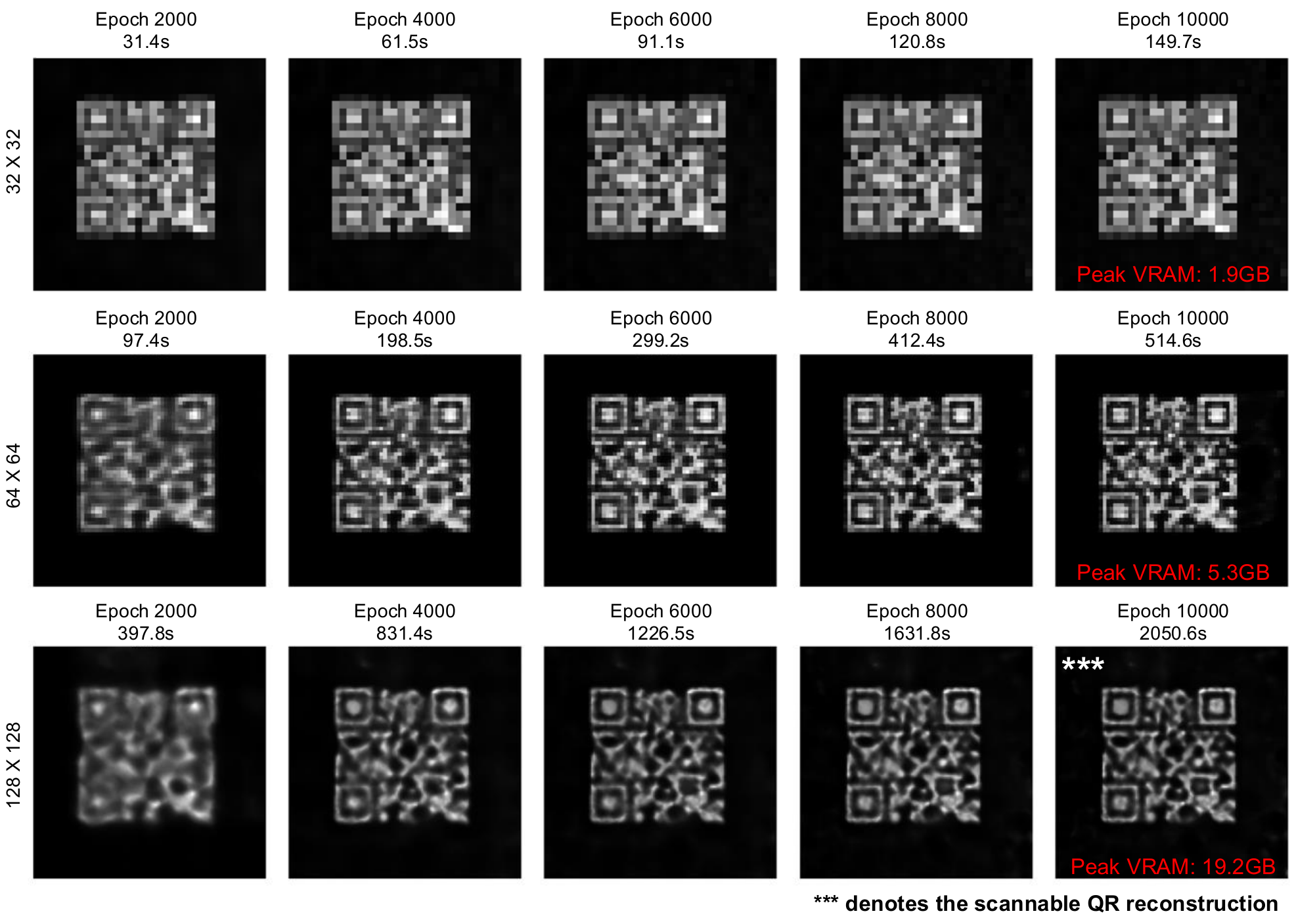}
\caption{\textbf{Resolution scaling and computational cost of motion-induced sub-pixel reconstruction.}
Motion-induced sub-pixel reconstruction beyond the native modulation-grid resolution.
Using the same sequence of 10,240 differential measurements obtained with a native \(32 \times 32\) modulation grid, we optimized NeuSPI separately on \(32 \times 32\), \(64 \times 64\), and \(128 \times 128\) reconstruction grids for 10,000 epochs each.
Columns show reconstruction progress throughout optimization, with cumulative training time reported above each reconstruction.
As the output resolution increases, progressively finer QR-code structures become recoverable, demonstrating that motion-induced sub-pixel sampling enables the recovery of spatial information beyond the native modulation-grid resolution.
Notably, measurements acquired using a native $32\times 32$ SPI system can be reconstructed into a scannable QR code at $128\times 128$ resolution.
This improvement is accompanied by increased computational and memory costs, with total optimization time increasing from 149.7\,s to 2050.6\,s and peak video random-access memory (VRAM) usage increasing from 1.9GB to 19.2GB as the output resolution increases.
}
\label{fig:sampling_res}
\end{figure}

In the manuscript, we demonstrated that NeuSPI can exploit motion-induced sub-pixel sampling to recover spatial details beyond the native modulation-grid resolution. Unlike conventional SPI reconstruction, which reconstructs images only on the native pattern grid, the proposed framework models both spatial coordinates and motion trajectories in a continuous domain. As a result, the reconstructed scene can be queried at arbitrary spatial resolutions, enabling sub-pixel-resolved reconstruction from measurements acquired using low-resolution modulation patterns.

While this capability improves reconstruction quality, it also increases computational cost because a larger number of spatial coordinates must be evaluated during optimization and inference. To investigate this trade-off, we perform an additional experiment analyzing the relationship between reconstruction resolution and computational complexity.

The QR-code dataset contained 10,240 differential single-pixel measurements obtained with a native \(32 \times 32\) modulation grid. A QR code was selected as the target object because successful reconstruction can be evaluated not only visually but also functionally through QR-code recognition. Consequently, the experiment provides a direct assessment of how effectively motion-induced sub-pixel sampling recovers information that is inaccessible at the native pattern resolution.

Supplementary Fig.~\ref{fig:sampling_res} shows reconstruction results. Using the same measurement sequence, we optimized NeuSPI separately on \(32 \times 32\), \(64 \times 64\), and \(128 \times 128\) reconstruction grids for 10,000 epochs each. As the reconstruction resolution increases, the recovered QR-code structure becomes progressively more recognizable. Although the native-resolution reconstruction captures the overall geometric layout of the QR code, many fine binary patterns remain poorly resolved. Increasing the reconstruction resolution enables the reconstruction of finer structures, resulting in substantially improved visual fidelity. Specifically, when measurements acquired using the native $32 \times 32$ modulation grid are reconstructed at $128 \times 128$ resolution, the resulting QR code becomes successfully scannable, indicating that the motion-induced sub-pixel information encoded in the measurements is sufficient to recover functionally meaningful spatial details beyond the native pattern resolution.

This improvement, however, comes at the expense of increased computational cost.
For a fixed optimization budget of 10,000 epochs, the total training time increased from approximately 149.7 s for $32 \times 32$ reconstruction to 514.6 s for $64 \times 64$ reconstruction and 2050.6 s for $128\times 128$ reconstruction. The observed increase closely follows the increase in the number of reconstructed pixels, indicating that the computational complexity scales approximately linearly with the number of queried spatial coordinates.

A similar trend is observed for GPU memory consumption. The peak VRAM usage increased from approximately 1.9 GB for $32\times 32$ reconstruction to 5.3 GB for $64\times 64$ reconstruction and 19.2 GB for $128 \times 128$ reconstruction. Therefore, although motion-induced sub-pixel reconstruction enables substantial resolution enhancement beyond the original modulation grid, practical deployment requires balancing reconstruction fidelity against computational and memory constraints.

\clearpage
\bibliographystylesupp{apsrev4-2}
\begingroup
\makeatletter
\immediate\write\@auxoutsupp{\string\bibdata{sm_references}}
\section*{Supplementary References}

\endgroup

\end{document}